\documentclass[pra,twocolumn,floatfix,superscriptaddress]{revtex4-1}
\usepackage{graphicx} 
\usepackage[normalem]{ulem}
\usepackage{multirow}
\usepackage{amsmath, calc}
\usepackage{hyperref}
\usepackage{bm}

\usepackage{color}

\hypersetup{colorlinks=true, citecolor=blue, urlcolor=blue, linkcolor=blue}

\date{29.09.2026}

\begin{document}

\title{Revised nuclear charge radii of lead isotopes from improved atomic isotope-shift factors}

\author{Sergey D.\ Prosnyak}
\email{prosnyak\_sd@pnpi.nrcki.ru, prosnyak.sergey@yandex.ru}
\affiliation{Petersburg Nuclear Physics Institute named by B.P. Konstantinov of National Research Centre
``Kurchatov Institute'', Gatchina, Leningrad District 188300, Russia}

\author{Leonid V.\ Skripnikov}
\email{skripnikov\_lv@pnpi.nrcki.ru,\\ leonidos239@gmail.com}
\homepage{http://www.qchem.pnpi.spb.ru}
\affiliation{Petersburg Nuclear Physics Institute named by B.P. Konstantinov of National Research Centre
``Kurchatov Institute'', Gatchina, Leningrad District 188300, Russia}
\affiliation{Saint Petersburg State University, 7/9 Universitetskaya nab., St. Petersburg, 199034 Russia}

\author{Anatoly E. Barzakh} 
\affiliation{Petersburg Nuclear Physics Institute named by B.P. Konstantinov of National Research Centre
``Kurchatov Institute'', Gatchina, Leningrad District 188300, Russia}

\begin{abstract}
The lead isotopic chain is a benchmark for nuclear-structure theory. Important information about nuclear properties can be obtained from an analysis of changes in mean-square charge radii. They are determined from experimental isotope-shift values, provided that the corresponding atomic factors have been established. However, there is a marked discrepancy between atomic factors determined using different procedures. The uncertainties of the existing atomic calculations are not well established. We performed high-precision relativistic coupled-cluster calculations of the field-, normal mass-, and specific mass-shift factors for both the 283.3- and 723-nm transitions in neutral lead. For the 723-nm transition, we adopted semiempirical factors obtained by combining the calculated 283.3-nm factors with an experimental King plot. These agree with the direct calculations. Combining the adopted atomic factors with the available isotope-shift values, we determined changes in mean-square charge radii relative to $^{208}\mathrm{Pb}$ with an estimated atomic-theory uncertainty of about 1\%. These results provide a reliable basis for testing nuclear-structure theories.
\end{abstract}

\maketitle
 
\section{Introduction}

Changes in nuclear mean-square charge radii provide important information about shell structure, pairing, and collective effects along isotopic chains~\cite{Campbell2016LaserSpectroscopy}. For short-lived nuclei, these changes can be determined from optical isotope-shift measurements~\cite{0954-3899-37-11-113101,Campbell2016LaserSpectroscopy}. An isotope shift (IS) has two main contributions: the field shift (FS), caused by a change in the nuclear charge distribution, and the mass shift (MS), caused by nuclear recoil~\cite{king1984isotope}. Reliable electronic FS and MS factors are therefore needed to convert measured isotope shifts into changes in nuclear mean-square charge radii~\cite{ANGELI201369,Sahoo2025ISReview}. In heavy many-electron atoms, calculating these factors requires an accurate treatment of both relativistic and electron-correlation effects~\cite{Sahoo2025ISReview,skripnikov2024isotopeQED}. Uncertainties in the atomic factors can limit the accuracy of charge radii extracted from precise spectroscopic measurements~\cite{Yang2022_exotic,Sahoo2025ISReview,skripnikov2024isotopeQED}.
For example, for the lead chain, the ratio of the ``atomic'' uncertainties in $\delta\langle r^2\rangle$ to the experimental ones reaches 387~\cite{renth2024collinear}.

The charge radii in the lead isotopic chain provide a testing ground for nuclear theory (see, for example,~\cite{Perera2021, Nakada2015} and references therein) due to the magic character of its proton number and the presence of the doubly magic $^{208}\mathrm{Pb}$ in this chain. Lead nuclei offer a wide range of nuclear-structure effects to study. Around $^{208}\mathrm{Pb}$, charge-radius data show clear shell effects and odd-even staggering~\cite{Anselment86}. On the neutron-deficient side, configurations with different shapes coexist near the neutron midshell at $N=104$~\cite{Andreyev2000}. The ground states of these Pb isotopes remain mainly spherical, but their charge radii are sensitive to small admixtures of other configurations and to correlations in the nuclear wave functions~\cite{DeWitte07,seliverstov2009charge}.

Optical isotope shifts are converted into mean-square charge-radius differences, $\delta\langle r^2\rangle$, with the aid of atomic factors. Accurate atomic factors are therefore important for comparing the quantitative scale and slope of the Pb charge-radius curve with nuclear-structure predictions and with the curves for neighboring elements. This was demonstrated for Tl, where the large spread among existing FS factors limited comparisons with Pb and Bi. Improved calculations reduced the atomic-theory uncertainty in the extracted mean-square charge-radius differences of Tl, allowing more reliable comparisons across the lead region~\cite{Penyazkov:2023}. 
The present calculations provide an updated set of atomic factors for the $6s^2 6p^2\,{}^3P_0 \to 6s^2 6p7s\,{}^3P_1^{\circ}$ 283.3-nm and the $6s^2 6p^2\,{}^1D_2 \to 6s^2 6p7s\,{}^3P_1^{\circ}$ 723-nm lines.

To convert these charge-radius differences into absolute radii, an independently determined reference radius is needed. A recent reanalysis of muonic $^{208}\mathrm{Pb}$ spectroscopy using
improved QED calculations yielded a recommended root-mean-square charge radius with reduced model dependence of $R=5.5062(17)$~fm~\cite{Sun2025PbRadius}, larger than the value adopted in commonly used
compilations~\cite{ANGELI201369}. An alternative determination using spectroscopy of Li-like Pb$^{79+}$ ions together with electron-scattering constraints has also been reported~\cite{YerokhinOhayon2026}. For the present analysis, we adopted the muonic-atom value quoted above as the reference radius
and combined it with the $\delta\langle r^2\rangle$ extracted using the new
atomic factors to obtain updated absolute radii for the Pb isotopic chain.

Extensive isotope-shift data for lead are available for the 283.3-nm transition. Thompson \textit{et al.} reported isotope shifts and hyperfine splittings for 15 nuclear states~\cite{Thompson1983}. Later measurements extended the data set to isotopes with $196\leq A\leq214$, except $A=213$. The resulting charge-radius systematics show the kink at $N=126$ and an increase in odd-even staggering toward the neutron-deficient side~\cite{Anselment86}.

For the 283.3-nm line, in-source resonance-ionization spectroscopy extended the measurements to even-$A$ Pb isotopes with $182\leq A\leq190$~\cite{DeWitte07} and odd-$A$ isotopes and isomers with $183\leq A\leq189$~\cite{seliverstov2009charge}. 
Complementary isotope-shift measurements for the 723-nm transition cover Pb isotopes with $187\leq A\leq207$~\cite{Dinger1987,Dutta1991,renth2024collinear}.
Different approaches were used for the determination of atomic factors. 
King and Wilson estimated the mass shift using pseudorelativistic Hartree–Fock (HFR) wave functions \cite{KingWilson1985}, whereas Fricke et al. tabulated a multiconfiguration Dirac–Fock (MCDF) value of the field-shift factor \cite{fricke1995nuclear}.
In other cases, the King-plot procedure~\cite{Fricke2004NuclearCR} was applied using independent information obtained from an analysis of K X-ray, electron-scattering, and muonic X-ray data for stable Pb isotopes~\cite{Thompson1983, fricke1995nuclear, Anselment86, Wasowicz2009Lead}. It should be noted that in these works, various sets of non-optical data were used, yielding FS-factor results that differed by approximately 30\%. In Ref.~\cite{Anselment86} the ``combined'' approach was implemented to reduce uncertainties. Namely, in the King-plot procedure, the MS factor was fixed in accordance with the calculations reported in Ref.~\cite{KingWilson1985}. As a result, the FS-factor uncertainty was reduced to 0.9\%. The atomic factors from~\cite{Anselment86} were used in numerous subsequent publications, including the most authoritative compilation of the radii data~\cite{ANGELI201369}.
However, the significant scatter in the values of the FS factor obtained using various sets of non-optical data indicates that the uncertainty reported in Ref.~\cite{Anselment86} can be underestimated. The subsequent analysis of IS for 24 Pb~I and Pb~II lines~\cite{Wasowicz2009Lead} illustrates the sensitivity of the extracted radii to the adopted calibration. The difference between $\delta\langle r^2\rangle$ values from Ref.~\cite{Anselment86} and Ref.~\cite{Wasowicz2009Lead} is approximately 7\% and is not covered by the ascribed uncertainties. In the present work, a different atomic calculation was performed to provide an independent atomic-theory calibration.

We calculated the FS and MS factors for 
both transitions
in neutral Pb using relativistic coupled-cluster theory.
The calculated 283.3-nm factors and the experimental King plot provide the semiempirical 723-nm factors adopted for extracting charge-radius differences. The direct 723-nm calculations provide a consistency check.
We estimated the uncertainties of the electronic factors and used the adopted factors to extract updated mean-square charge-radius differences relative to $^{208}\mathrm{Pb}$ from the available isotope-shift measurements. We also determined absolute root-mean-square charge radii using the revised $^{208}\mathrm{Pb}$ reference radius~\cite{Sun2025PbRadius}.

\section{Theory and Computational Details}

We define the isotope shift of a transition frequency between isotopes $A$ and $A'$ as $\Delta\nu^{A,A'}=\nu^{A}-\nu^{A'}$. The IS is connected with $\delta\left\langle r^2\right\rangle^{A,A'}$ by the relation~\cite{Campbell2016LaserSpectroscopy}:
\begin{equation}
\label{freq}
\Delta\nu^{A,A'}
=\left(k_{\rm NMS}+k_{\rm SMS}\right)
\left(\frac{1}{M_{A}}-\frac{1}{M_{A'}}\right)
+F\,\delta\left\langle r^2\right\rangle^{A,A'},
\end{equation}
where $M_A$ is the mass of isotope $A$, $k_{\rm NMS}$ and $k_{\rm SMS}$ are the normal and specific mass-shift constants (NMS and SMS), respectively, and $F$ is the FS constant. 
We also define $k_{\rm MS}=k_{\rm NMS}+k_{\rm SMS}$ and
$\delta\langle r^2\rangle^{A,A'}=\langle r^2\rangle^{A}-\langle r^2\rangle^{A'}$. 
In previous works, in Eq.~(\ref{freq}), the parameter $\lambda$ was often used instead of $\delta\left\langle r^2\right\rangle$. This parameter accounts for the contribution of higher-order radial moments~\cite{Fricke2004NuclearCR}. It has been shown that the following relation holds: $\lambda\approx K(Z)\,\delta\left\langle r^2\right\rangle$~\cite{Torbohm1985}. Accordingly, the second term in Eq.~(\ref{freq}) takes the form $F_{\lambda}\cdot\lambda$ with $F \approx K(Z) F_{\lambda}$. For lead, the $K$ coefficient was calculated in Ref.~\cite{Thompson1983}: $K(82)=0.93(2)$. 
In the present work, this conversion is used only for comparison
with literature $F_\lambda$ values. Our calculated and
King-plot-derived factors and the extracted
$\delta\langle r^2\rangle$ values do not depend on it.

We define the FS constant as the derivative of the transition frequency with respect to the mean-square charge radius, evaluated at the reference charge distribution of $^{208}\mathrm{Pb}$:
\begin{equation}
\label{FSdef}
F=
\left.
\frac{\partial\nu}{\partial\langle r^2\rangle}
\right|_{\langle r^2\rangle=\langle r^2\rangle_{^{208}\mathrm{Pb}}},
\end{equation}
where $\langle r^2\rangle_{^{208}\mathrm{Pb}}$ is the reference mean-square charge radius~\cite{Sun2025PbRadius}. Equation~(\ref{freq}) includes the leading field- and mass-shift contributions. Changes in nuclear deformation and nuclear polarization can produce additional nuclear-structure-dependent terms~\cite{Yang2022_exotic,Zubova:2014,Wansbeek2012}, which were not considered in the present calculations, although in highly charged ions they can reach the percent level relative to the FS~\cite{Zubova:2014}. These additional contributions are not included in the quoted uncertainties. 

Within the Breit approximation and to first order in the electron-to-nucleus mass ratio $m/M$, the relativistic recoil Hamiltonian can be separated into the NMS and SMS operators~\mbox{\cite{shabaev1985mass,palmer1987reformulation,shabaev1988nucl,shabaev1994relativistic}}:
\begin{equation}
\label{opNMS}
H_{\rm NMS}=\frac{1}{2M}\sum_i
\left\{
\mathbf{p}_i^2-\frac{\alpha Z}{r_i}
\left[
\bm{\alpha}_i+
\frac{(\bm{\alpha}_i\!\cdot\!\mathbf{r}_i)\mathbf{r}_i}{r_i^2}
\right]\!\cdot\!\mathbf{p}_i
\right\},
\end{equation}
\begin{equation}
\label{opSMS}
H_{\rm SMS}=\frac{1}{2M}\sum_{i\ne k}
\left\{
\mathbf{p}_i\!\cdot\!\mathbf{p}_k-\frac{\alpha Z}{r_i}
\left[
\bm{\alpha}_i+
\frac{(\bm{\alpha}_i\!\cdot\!\mathbf{r}_i)\mathbf{r}_i}{r_i^2}
\right]\!\cdot\!\mathbf{p}_k
\right\}.
\end{equation}
Here, $M$ is the nuclear mass, $Z$ is the nuclear charge number, $\alpha$ is the fine-structure constant, $\mathbf{r}_i$ and $\mathbf{p}_i$ are the position and momentum operators of electron $i$, and $\bm{\alpha}_i$ is the corresponding vector of Dirac matrices. The NMS operator is a one-electron operator, whereas the SMS operator is a two-electron operator.

In the correlated calculations of the FS and MS factors,
we used the finite-field approach described in detail in Ref.~\cite{skripnikov2024isotopeQED}.
The theoretical framework and additional technical details are summarized in Appendix~\ref{app:theory}.
The baseline FS, NMS, and SMS factors and transition energies (TEs) for both transitions were obtained from relativistic all-electron state-specific single-reference coupled cluster calculations with single and double excitations and perturbative triple excitations, CCSD(T) calculations~\cite{Visscher:96} using the four-component Dirac-Coulomb Hamiltonian, with all 82 electrons of Pb correlated and the virtual-orbital energy cutoff set to 10,000~hartree to describe inner-core electron correlation accurately~\cite{skripnikov2015theoreticalThF,Skripnikov:17a}.
The orbitals were obtained from a Dirac-Hartree-Fock (DHF) calculation for the Pb$^{2+}$ ion. 
For calculations of the FS factors and TEs, we used the LbasExt basis set, obtained from Dyall's AAE4Z basis set~\cite{Dyall:06,Dyall:12} by adding 3 tight $s$-type and 3 tight $p$-type functions, together with 4 diffuse $s$-type, 3 diffuse $p$-type, and 2 diffuse $d$-type functions, as well as an expanded set of $g$-, $h$-, and $i$-type functions generated using the procedure described in Refs.~\cite{Skripnikov:13a,Athanasakis2025}. Tight functions, which have large exponents, improve the description of the electronic wave function near the nucleus. Diffuse functions improve the description of the excited-state wave functions in the valence region.
The composition of this basis set is listed in Table~\ref{table0}. To estimate the uncertainty due to basis-set incompleteness, we performed similar calculations using the smaller Lbas basis set, which excludes the additional high-angular-momentum functions (see Table~\ref{table0}). The basis set uncertainty was estimated from the difference between the results obtained with the LbasExt and Lbas basis sets.

\begin{table}[tbp]
    \caption{Composition of the basis sets used in the calculations, listed in order of increasing size.}
    \centering
    \begin{tabular}{ll}
    \hline
    \hline
      Basis set \quad  &  Functions\\
      \hline
      Sbas   &  31$s$, 27$p$, 17$d$, 9$f$, 1$g$\\
      Mbas   &  35$s$, 31$p$, 23$d$, 13$f$, 4$g$, 1$h$\\      
      Lbas   &  42$s$, 38$p$, 24$d$, 16$f$, 10$g$, 4$h$, 1$i$\\
      LbasExt   &  42$s$, 38$p$, 24$d$, 16$f$, 11$g$, 7$h$, 4$i$\\
      
      \hline
      \hline
      \end{tabular}
\label{table0}
\end{table}
For the TEs and FS factors, correlation effects beyond perturbative triples were estimated in a reduced 22-electron correlation space. The corrections from full triple and perturbative quadruple excitations~\cite{Bartlett:2007,Kallay:6} were evaluated as the 22e-CCSDT $-$ 22e-CCSD(T) difference using the Mbas basis set and the 22e-CCSDT(Q) $-$ 22e-CCSDT difference using the Sbas basis set, respectively. The Mbas basis set was obtained from Dyall's AAE3Z basis set~\cite{Dyall:02,Dyall:06,Dyall:12} by adding 1 tight $s$-type, 1 tight $p$-type, and 3 tight $d$-type functions, together with 4 diffuse $s$-type, 3 diffuse $p$-type, and 2 diffuse $d$-type functions. The Sbas basis set was obtained from Dyall's AE2Z basis set~\cite{Dyall:02,Dyall:06,Dyall:12} by adding 3 tight $s$-type and 3 tight $p$-type functions, together with 3 diffuse $s$-type, 3 diffuse $p$-type, and 2 diffuse $d$-type functions (see Table~\ref{table0}).
The uncertainties of these corrections were conservatively set to 100\% of their magnitudes, since each correction was calculated using only one set of computational parameters.

The baseline calculations of the NMS factors were performed at the CCSD(T) level using the Lbas basis set, with the basis-set uncertainty estimated by comparing the results obtained using the Lbas and Mbas basis sets.
Calculating the SMS factor is technically challenging because $H_{\rm SMS}$ is a two-electron operator. Therefore, the baseline relativistic all-electron CCSD(T) calculations of the SMS factor were performed using the Mbas basis set. The basis-set correction was then evaluated as the difference between the Lbas and Mbas results at the CCSD level, with the other computational settings unchanged. The uncertainties due to the approximate treatment of electron correlation in the NMS and SMS factors were estimated from the differences between the all-electron CCSD(T) and CCSD results obtained using the Lbas and Mbas basis sets, respectively.

The calculations described above used a Gaussian nuclear charge distribution. The correction to the FS constant for the Fermi nuclear charge-distribution model was calculated
using the \textsc{hfd} code as the difference between the results obtained with the Fermi and Gaussian models at the open-shell DHF level, with the self-consistent wave functions optimized separately for the lower and upper states of each transition. 
With the Gaussian nuclear charge distribution and the Dirac-Coulomb Hamiltonian, the open-shell DHF calculations gave $F_{\rm DHF}^{283.3\,\text{nm}}=17.6$~$\mathrm{GHz}/\mathrm{fm}^2$ and $F_{\rm DHF}^{723\,\text{nm}}=23.3$~$\mathrm{GHz}/\mathrm{fm}^2$.
These values differ from the corresponding CCSD(T) results by about 2\% and 6\%, respectively, which supports the use of the open-shell DHF approximation to estimate these corrections. 
The Fermi model was adopted as the more realistic description of the nuclear charge distribution, with half the magnitude of the Fermi--Gaussian correction retained as an estimate of the residual nuclear-model uncertainty.
The correction for the Breit electron-electron interaction was calculated at the same level. To obtain numerically stable values for these corrections, we calculated the $F$ constants as the differences between the expectation values of the derivative of the electron-nucleus interaction operator with respect to the mean-square charge radius in the upper and lower states, using their respective self-consistent wave functions. 
We conservatively assigned 100\% relative uncertainties to the Breit corrections to allow for their evaluation at the DHF level and the neglect of frequency-dependent contributions.

The individual theoretical uncertainty contributions were combined in quadrature.

Locally modified versions of the \textsc{dirac}~\cite{Saue:2020} program package were used to evaluate one- and two-electron integrals in the DHF orbital basis and to calculate the TEs and the FS and NMS factors at the CCSD and CCSD(T) levels. Correlation effects beyond CCSD(T) for the TEs and FS factors were evaluated using the \textsc{mrcc}~\cite{Kallay:1,Kallay:2,Kallay:6} code. The SMS factor was calculated at the CCSD(T) level using the \textsc{mrcc} code. The CCSD calculations used to evaluate its basis-set correction and correlation uncertainty were performed using the \textsc{exp-t}~\cite{Oleynichenko_EXPT,EXPT_website} program package. Matrix elements of the NMS and SMS operators were calculated using the code developed in Ref.~\cite{Penyazkov:2023}. 
The corrections for the nuclear charge-distribution model and the Breit interaction contributions were calculated using the \textsc{hfd} code~\cite{HFD,HFDB}.

\section{Results and Discussion}

The calculated transition energies and electronic factors 
are listed in Tables~\ref{table_E283},~\ref{table_fs283},~\ref{table_ms283}, and~\ref{tab:factors_723nm}. 
The calculated transition energies differ from experiment by approximately 0.6\% and 0.7\% for the 283.3- and 723-nm transitions, respectively, and agree within their estimated uncertainties. This agreement provides an additional consistency check of the calculations.

\begin{table}[tbp]
\caption{\label{table_E283}
Directly calculated transition energies (TEs), in cm$^{-1}$, for the
$6s^2 6p^2\,{}^3P_0 \to 6s^2 6p7s\,{}^3P_1^{\circ}$ (283.3~nm)
and $6s^2 6p^2\,{}^1D_2 \to 6s^2 6p7s\,{}^3P_1^{\circ}$ (723~nm)
transitions in Pb~I, compared with experiment. The DHF and CCSD values are shown for comparison. Each total is obtained by adding the listed corrections to the corresponding 82e-CCSD(T) value. Parentheses denote estimated uncertainties.
}
\begin{ruledtabular}
\begin{tabular}{lrr}
  & ${}^3P_0 \to {}^3P_1^{\circ}$
  & ${}^1D_2 \to {}^3P_1^{\circ}$ \\
\hline
DHF & 26904 & 10315\\
82e-CCSD & 34600 & 13288 \\
82e-CCSD\mbox{(T)} & 35120 & 13634\\
22e-CCSDT $-$ 22e-CCSD\mbox{(T)} & +70(70) & -12(12)\\
22e-CCSDT\mbox{(Q)} $-$ 22e-CCSDT & +9(9) & 0(1)\\
Basis-set incompleteness & 0(241) & 0(135)\\
Breit & -120(120) & +112(112)\\
Total & 35079(279) & 13733(175)\\
Experiment~\cite{Wood:68} & 35287.2244 & 13829.4262\\
\end{tabular}
\end{ruledtabular}
\end{table}

\begin{figure}
   \centering
   \includegraphics[width=1\linewidth]{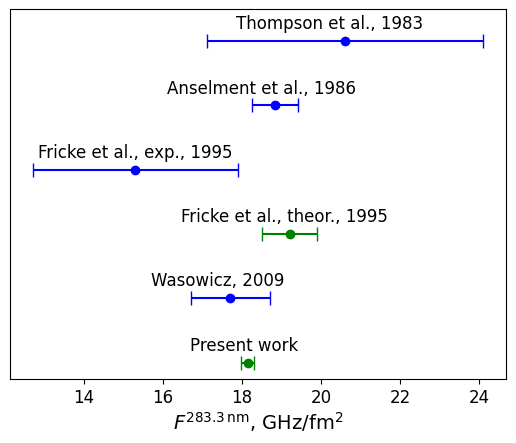}
   \caption{   
   FS constant $F^{283.3\,\mathrm{nm},\mathrm{th}}$ calculated in the present work, compared with effective $F^{283.3\,\text{nm}}$ values obtained from the $F_{\lambda}^{283.3\,\text{nm}}$ values reported in previous studies~\cite{Thompson1983, Anselment86, fricke1995nuclear, Wasowicz2009Lead} using $F^{283.3\,\text{nm}}=(0.93(2))F_{\lambda}^{283.3\,\text{nm}}$. For these converted values, the total uncertainty includes contributions from both $F_{\lambda}^{283.3\,\text{nm}}$ and the conversion factor $0.93(2)$. Theoretical values are shown in green, and values obtained from analyses of experimental data are shown in blue.
   }
   \label{fig:f_comparison}
\end{figure}

The corrections from full triple and perturbative quadruple excitations for the FS constants are small and partly cancel (see Table~\ref{table_fs283}). 
As shown in Tables~\ref{table_fs283} and~\ref{table_E283}, the estimated uncertainty arising from basis-set incompleteness does not exceed 0.3\% of the FS constants and is less than half that for the TEs. The Breit correction 
and the nuclear charge-distribution correction 
for both FS factors have opposite signs and partly cancel. Adding all contributions gives the directly calculated FS factors
\begin{align*}
F^{283.3\,\mathrm{nm},\mathrm{th}} &= 18.14(16)~\mathrm{GHz}/\mathrm{fm}^2,\\
F^{723\,\mathrm{nm},\mathrm{th}} &= 22.12(22)~\mathrm{GHz}/\mathrm{fm}^2.
\end{align*}
For the 283.3-nm transition, the relative uncertainty of $F^{283.3\,\mathrm{nm},\mathrm{th}}$ is therefore about 0.9\%. The present value agrees with those reported in Refs.~\cite{Thompson1983,Wasowicz2009Lead}, while the other literature determinations have different central values (see Table~\ref{table_fs283} and Fig.~\ref{fig:f_comparison}).

\begin{table}[tbp]
\caption{\label{table_fs283}Directly calculated FS constants $F$ (in $\mathrm{GHz}/\mathrm{fm}^2$) for the 283.3- and 723-nm transitions. The adopted semiempirical 723-nm factor is listed separately.
For comparison, literature values reported as $F_{\lambda}$ were converted using $F=0.93(2)F_{\lambda}$. The relative uncertainties of $F_{\lambda}$ and the conversion factor were added linearly. The 723-nm value from Renth~\cite{renth2024collinear} is quoted without rescaling.
}
\begin{ruledtabular}
\begin{tabular}{lrr}
 & \shortstack{283.3 nm\\$F^{\mathrm{th}}$} & \shortstack{723 nm\\$F^{\mathrm{th}}$} \\
\colrule
DHF & 16.72 & 21.51\\
82e-CCSD\mbox{(T)} & 18.01 & 22.00\\
22e-CCSDT $-$ 22e-CCSD\mbox{(T)} & $-0.02(2)$ & $+0.05(5)$\\
22e-CCSDT\mbox{(Q)} $-$ 22e-CCSDT & $+0.05(5)$ & $-0.03(3)$\\
Basis-set incompleteness & 0.00(4) & 0.00(5)\\
Breit & $-0.10(10)$ & $-0.16(16)$\\
Nuclear model & $+0.20(10)$ & $+0.26(13)$\\
Total & 18.14(16) & 22.12(22)\\
 & & $F^{\mathrm{sem}}$ \\
Adopted (King plot) & --- & 22.20(21)\\
 & \multicolumn{2}{c}{Literature $F$} \\
Thompson et al., 1983~\cite{Thompson1983} & 20.6(35) & ---\\
Anselment et al., 1986~\cite{Anselment86} & 18.84(58) & ---\\
Dinger et al., 1987~\cite{Dinger1987} & --- & 22.99(89)\\
Dutta et al., 1991~\cite{Dutta1991} & --- & 22.88(96)\\
Fricke et al., exp., 1995~\cite{fricke1995nuclear} & 15.3(26) & ---\\
Fricke et al., theor., 1995~\cite{fricke1995nuclear} & 19.2(7)$^a$ & ---\\
Wasowicz, 2009~\cite{Wasowicz2009Lead} & 17.7(10) & 21.4(12)\\
Renth, 2024~\cite{renth2024collinear} & --- & 18.6(19)\\
\end{tabular}
\end{ruledtabular}
\begin{flushleft}
$^a$ The uncertainty budget was not documented sufficiently to assess its completeness.
\end{flushleft}
\end{table}

The mass-shift constants depend much more strongly on electron correlation (see Table~\ref{table_ms283}). At the DHF level, the large positive SMS contribution gives a total mass-shift constant of $k_{\rm MS}=4322$~GHz\,u for the 283.3-nm transition. Including single and double excitations changes both the magnitude and sign of this constant. Perturbative triples then change the CCSD value by $77$~GHz\,u.
The NMS factor also changes sign when electron correlation is included, although the higher-order correlation effects captured by perturbative triple excitations are smaller than those for the SMS factor.
After including the basis-set correction, the recommended 283.3-nm constants are
\begin{align*}
k_{\rm NMS}^{283.3\,\mathrm{nm},\mathrm{th}} &= -570(25)~\mathrm{GHz}\,\mathrm{u},\\
k_{\rm SMS}^{283.3\,\mathrm{nm},\mathrm{th}} &= 306(57)~\mathrm{GHz}\,\mathrm{u},\\
k_{\rm MS}^{283.3\,\mathrm{nm},\mathrm{th}} &= -264(62)~\mathrm{GHz}\,\mathrm{u}.
\end{align*}

\begin{figure}
   \centering
   \includegraphics[width=1\linewidth]{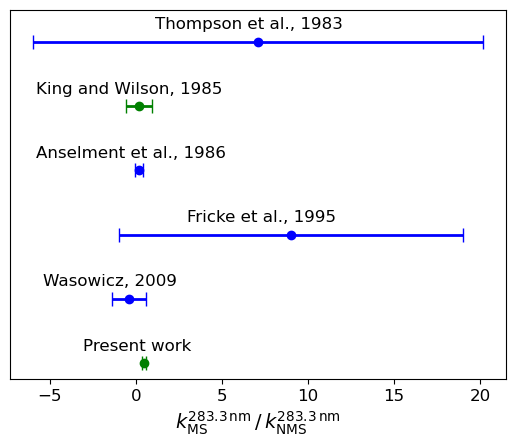}
   \caption{Ratio $k_{\mathrm{MS}}^{283.3\,\text{nm}}\,/\,k_{\mathrm{NMS}}^{283.3\,\text{nm}}$ calculated in the present work, compared with values from previous studies. The literature ratios use the classical NMS value $-m_e\nu$, where $m_e$ is the electron mass and $\nu$ is the transition frequency. Theoretical values are shown in green, and values obtained from analyses of experimental data are shown in blue.
   }
   \label{fig:m_comparison}
\end{figure}

The main source of uncertainty in $k_{\rm MS}$ is the correlation contribution to $k_{\rm SMS}$. However, for the 283.3-nm transition and all isotope pairs relative to $^{208}\mathrm{Pb}$ considered below, the mass-shift contribution to the isotope shift is less than about 1\% of the field-shift contribution.
The uncertainty in the mass term therefore has only a small effect on the extracted charge-radius differences.
The $k_{\rm MS}^{283.3\,\mathrm{nm},\mathrm{th}}$ value obtained in the present work is compared with previous results in Table~\ref{table_ms283} and Fig.~\ref{fig:m_comparison}. It is in good agreement with the values reported in Refs.~\cite{Thompson1983,KingWilson1985,Anselment86,fricke1995nuclear,Wasowicz2009Lead}.

For the 723-nm transition, the directly calculated NMS and SMS contributions largely cancel, resulting in a small total mass-shift factor (Table~\ref{tab:factors_723nm}).

\begin{table}[tbp]
\caption{\label{table_ms283}Directly calculated NMS, SMS, and total MS constants (in $\mathrm{GHz}\,\mathrm{u}$) for the 283.3-nm transition at different levels of electronic-structure theory, together with literature values for the total MS constant. 
}
\begin{ruledtabular}
\begin{tabular}{lrrr}
 & $k_{\rm NMS}^{\mathrm{th}}$ & $k_{\rm SMS}^{\mathrm{th}}$ & $k_{\rm MS}^{\mathrm{th}}$ \\
\colrule%
DHF & $574$ & $3748$ & $4322$\\
82e-CCSD & -595 & $277$ & -318\\
82e-CCSD\mbox{(T)} & -570 & $329$ & -241\\
Basis-set correction & $0.0(1)$ & $-23(23)$ & $-23(23)$\\
Total & -570(25) & $306(57)$ & -264(62)\\
\multicolumn{3}{l}{Literature} & $k_{\rm MS}$ \\
Thompson et al., 1983~\cite{Thompson1983}& & & -4122(7606)${}^a$\\
King and Wilson, 1985~\cite{KingWilson1985}& & & -110(435)${}^a$\\
Anselment et al., 1986~\cite{Anselment86}& & & -110(145)${}^a$\\
Fricke et al., 1995~\cite{fricke1995nuclear}& & & -5227(5808)${}^a$\\
Wasowicz, 2009~\cite{Wasowicz2009Lead}& & & 230(600)${}^a$\\
\end{tabular}
\end{ruledtabular}
\begin{flushleft}
$^a$ The sign is reversed due to a different sign convention.
\end{flushleft}
\end{table}

\begin{figure}
   \centering
   \includegraphics[width=1\linewidth]{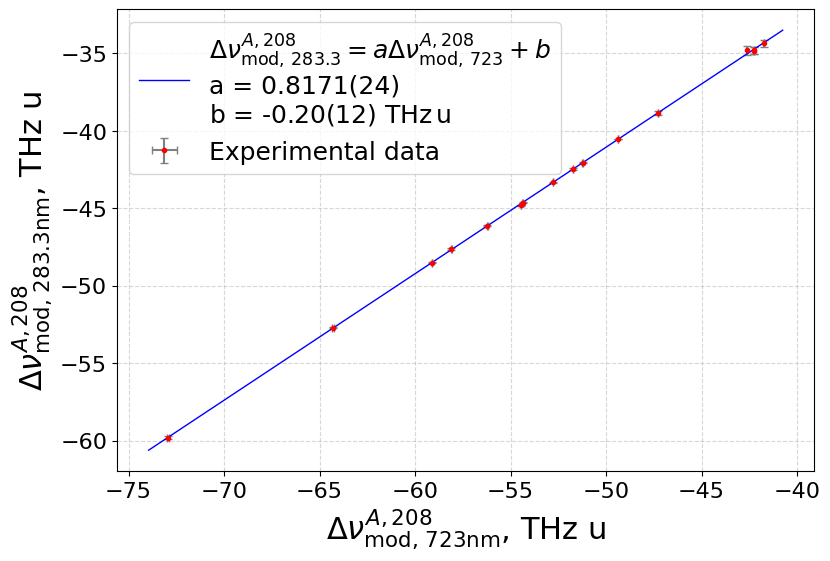}
   \caption{
   King plot of the modified isotope shifts measured for the 283.3-nm transition~\cite{Anselment86, DeWitte07, seliverstov2009charge} against those measured for the 723-nm transition~\cite{renth2024collinear}.
   Red markers denote the experimental data, while the blue line indicates the fit obtained using the York method~\cite{York04}.
   The reduced chi-squared value ($\chi^2/\text{d.o.f.}$) is 0.57.
   }
   \label{fig:king_plot}
\end{figure}

For charge-radius extraction, we use the calculated 283.3-nm factors to obtain a semiempirical calibration of the 723-nm line through an experimental King plot.
For the King-plot fit~\cite{King:63,king1984isotope}, the modified isotope shift is defined as follows:
\begin{equation}
\label{freq_mod}
    \Delta\nu^{A, A'}_{\text{mod}} =  \Delta\nu^{A, A'}\left(\frac{1}{M_{A}}-\frac{1}{M_{A'}}\right)^{-1}.
\end{equation}
For lead isotopes in their ground states ($A = \text{187 -- 190}$ and $A = \text{196 -- 207}$), high-precision isotope shifts relative to $^{208}\mathrm{Pb}$ were measured for both the 283.3-nm transition~\cite{Anselment86,DeWitte07,seliverstov2009charge} and the 723-nm transition~\cite{renth2024collinear}. The resulting King plot is shown in Fig.~\ref{fig:king_plot}. The vertical and horizontal axes show the modified isotope shifts $\Delta\nu^{A, 208}_{\text{mod, 283.3 nm}}$ and $\Delta\nu^{A, 208}_{\text{mod, 723 nm}}$, respectively, as defined in Eq.~(\ref{freq_mod}). A linear fit using the York method~\cite{York04} yields a slope of $a = 0.8171(24)$ and an intercept of $b = -0.20(12)\text{ THz u}$. The reduced chi-squared value ($\chi^2/\text{d.o.f.}$) is 0.57, indicating that the data are consistent with the linear model. The correlation between the fitted parameters $a$ and $b$ is characterized by the covariance matrix~$\Sigma$:
\[
\Sigma = 
\begin{pmatrix}
  \sigma_a^2 & \sigma_{ab} \\
  \sigma_{ab} & \sigma_b^2
\end{pmatrix}
=
\begin{pmatrix}
  5.5901\cdot10^{-6} & 2.9293\cdot10^{-4} \\
  2.9293\cdot10^{-4} & 1.5432\cdot10^{-2}
\end{pmatrix},
\]
where $\sigma_a$ and $\sigma_b$ denote the standard deviations (uncertainties) of the slope and intercept, respectively, and $\sigma_{ab}$ is their covariance. It follows from Eqs.~(\ref{freq}) and~(\ref{freq_mod}) that the slope of the King plot is the ratio of the field-shift constants, $a = F^{283.3\,\text{nm}}/F^{723\,\text{nm}}$, while the intercept is given by $b=k_{\text{MS}}^{283.3\,\text{nm}}-k_{\text{MS}}^{723\,\text{nm}}F^{283.3\,\text{nm}}/F^{723\,\text{nm}}$.
Combined with the calculated 283.3-nm factors, these relations yield the semiempirical factors $F^{723\,\mathrm{nm},\mathrm{sem}}=22.20(21)~\mathrm{GHz}/\mathrm{fm}^2$ and $k_{\mathrm{MS}}^{723\,\mathrm{nm},\mathrm{sem}}=-78(170)~\mathrm{GHz}\,\mathrm{u}$.
These semiempirical values agree with the directly calculated factors $F^{723\,\mathrm{nm},\mathrm{th}}=22.12(22)~\mathrm{GHz}/\mathrm{fm}^2$ and $k_{\mathrm{MS}}^{723\,\mathrm{nm},\mathrm{th}}=-15(31)~\mathrm{GHz}\,\mathrm{u}$, reported in Tables~\ref{table_fs283} and~\ref{tab:factors_723nm}, respectively, providing a consistency check of the calculations. For the subsequent charge-radius analysis, we adopt the
semiempirical 723-nm factors because, within the uncertainty-propagation
scheme used here and with their covariance included, they yield slightly smaller uncertainties
in the extracted $\delta\langle r^2\rangle^{A,208}$ values
than the directly calculated factors for the isotope pairs
considered here.

\begin{figure}[t]
   \centering
   \includegraphics[width=1\linewidth]{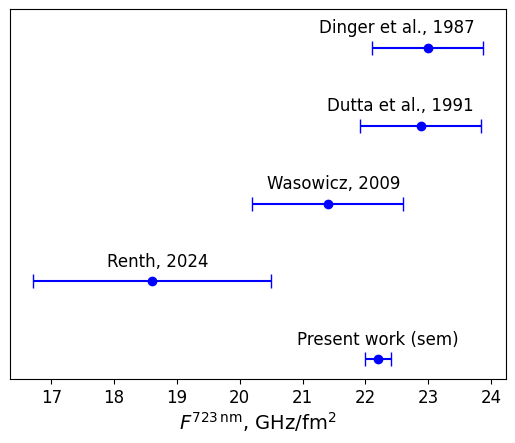}
   \caption{
   The adopted semiempirical field-shift factor $F^{723\,\mathrm{nm},\mathrm{sem}}$ (in $\mathrm{GHz}/\mathrm{fm}^2$) obtained in 
   the present work
   for the 723-nm line, compared with the values obtained in previous studies~\cite{Dinger1987, Dutta1991, Wasowicz2009Lead, renth2024collinear}.
The data points from Refs.~\cite{Dinger1987,Dutta1991,Wasowicz2009Lead}
were rescaled by a factor of 0.93(2).
   }
   \label{fig:f723_comparison}
\end{figure}

\begin{figure}[tbp]
   \centering
   \includegraphics[width=1\linewidth]{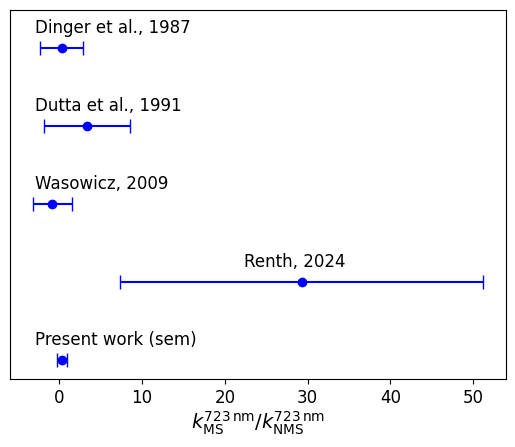}
   \caption{
   Ratio $k_{\mathrm{MS}}^{723\,\mathrm{nm},\mathrm{sem}}/k^{723\,\mathrm{nm}}_{\mathrm{NMS}}$ obtained in 
   the present work
   for the 723-nm line, compared with the values obtained in previous studies~\cite{Dinger1987, Dutta1991, Wasowicz2009Lead, renth2024collinear}.
   }
   \label{fig:m723_comparison}
\end{figure}

The adopted semiempirical factors $F^{723\,\mathrm{nm},\mathrm{sem}}$ and $k_{\mathrm{MS}}^{723\,\mathrm{nm},\mathrm{sem}}$ are compared with literature values in Tables~\ref{table_fs283} and~\ref{tab:factors_723nm}, respectively, and in Figs.~\ref{fig:f723_comparison} and~\ref{fig:m723_comparison}.
The semiempirical factors agree with the values reported in Refs.~\cite{Dinger1987,Dutta1991,Wasowicz2009Lead}, while the central values from Ref.~\cite{renth2024collinear} differ more substantially and have much larger uncertainties.

\begin{table}[tbp]
\caption{\label{tab:factors_723nm}Directly calculated NMS, SMS, and total MS constants (in $\mathrm{GHz}\,\mathrm{u}$) for the 723-nm transition at different levels of electronic-structure theory, together with the adopted semiempirical and literature values for the total MS constant. 
}
\begin{ruledtabular}
\begin{tabular}{lrrr}
 & $k_{\rm NMS}^{\mathrm{th}}$ & $k_{\rm SMS}^{\mathrm{th}}$ & $k_{\rm MS}^{\mathrm{th}}$ \\
\colrule
DHF & 189& 1513 & 1702\\
82e-CCSD & -268& 229 & -39\\
82e-CCSD\mbox{(T)} & -267& 258 & -9\\
Basis-set correction & 0(7) & -6(6) & -6(9)\\
Total & -267(7) & 252(30) & -15(31)\\
 & & & $k_{\rm MS}^{\mathrm{sem}}$ \\
Adopted (King plot) & --- & --- & $-78(170)$\\
\multicolumn{3}{l}{Literature} & $k_{\rm MS}$ \\
Dinger et al., 1987~\cite{Dinger1987} & --- & --- & -68(591)\\
Dutta et al., 1991~\cite{Dutta1991} & --- & --- & $-763(1178)^{a}$\\
Wasowicz, 2009~\cite{Wasowicz2009Lead} & --- & --- & $200(540)^{a}$\\
Renth, 2024~\cite{renth2024collinear} & --- & --- & $-6668(4992)^{a}$\\
\end{tabular}
\end{ruledtabular}
\begin{flushleft}
$^a$ The sign is reversed due to a different sign convention.
\end{flushleft}
\end{table}

The mean-square charge-radius differences $\delta\langle r^2\rangle^{A,208}$ were extracted from the measured isotope shifts using Eq.~(\ref{freq}). For the 283.3-nm transition, we used the directly calculated factors $F^{283.3\,\mathrm{nm},\mathrm{th}}$ and $k_{\mathrm{MS}}^{283.3\,\mathrm{nm},\mathrm{th}}$. For the 723-nm transition, we used the adopted semiempirical factors $F^{723\,\mathrm{nm},\mathrm{sem}}$ and $k_{\mathrm{MS}}^{723\,\mathrm{nm},\mathrm{sem}}$, retaining their covariance in the uncertainty propagation.
When isotope-shift data were available for both transitions, we adopted the resulting charge-radius difference with the smaller total uncertainty. 
The resulting mean-square charge-radius differences are listed in Table~\ref{radius_uni}.

\begin{table*}[tp]
\caption{\label{radius_uni}Mean-square charge-radius differences $\delta\langle r^2\rangle^{A,208}$ and absolute root-mean-square charge radii $R$ of Pb isotopes.
$I$ denotes nuclear spin, and $m$ an isomer. Parentheses give experimental uncertainties, including King-plot uncertainties for our 723-nm results. Braces give quoted literature uncertainties or our total uncertainties. For $R$, the two braces give alternative total uncertainties using the recommended ($0.0017$~fm) and 2pF-fit ($0.0005$~fm) uncertainties of the $^{208}\mathrm{Pb}$ reference radius~\cite{Sun2025PbRadius}, respectively.}
\begin{ruledtabular}
\scalebox{0.95}{
\footnotesize
\begin{tabular}{lccccc}
\multirow{2}{*}{Isotope} & \multirow{2}{*}{$I$} &\multicolumn{3}{c}{$\delta\langle r^2\rangle^{A,208}$ (fm$^2$)} & \multirow{2}{*}{$R$ (fm)}\\
 & & Refs. ~\cite{Anselment86, Dinger1987, Dutta1991, DeWitte07, seliverstov2009charge} 
 &Ref.~\cite{Wasowicz2009Lead} & Present work  & \\
\colrule%
182 & 0 & $-1.299(12)\{25\}$\footnotemark[1] &$-1.400\{32\}$& -1.344(14)\{18\}\footnotemark[5]& $5.3828\{24\}\{18\}_{\mathrm{2pF}}$\\
183 & $3/2$ & $-1.215(8)\{13\}$\footnotemark[1] &$-1.308\{29\}$& -1.256(8)\{14\}\footnotemark[5]& $5.3910\{22\}\{14\}_{\mathrm{2pF}}$\\
183$m$ & $13/2$ & $-1.246(8)\{13\}$\footnotemark[1] &$-1.342\{30\}$& -1.288(8)\{14\}\footnotemark[5]& $5.3880\{22\}\{14\}_{\mathrm{2pF}}$\\
184 & 0 & $-1.150(5)\{13\}$\footnotemark[1] &$-1.239\{27\}$& -1.189(6)\{12\}\footnotemark[5]& $5.3971\{21\}\{12\}_{\mathrm{2pF}}$\\
185 & $3/2$ & $-1.093(8)\{13\}$\footnotemark[1] &$-1.178\{26\}$& -1.130(8)\{13\}\footnotemark[5]& $5.4026\{21\}\{13\}_{\mathrm{2pF}}$\\
185$m$ & $13/2$ & $-1.125(8)\{13\}$\footnotemark[1] &$-1.212\{26\}$& -1.163(8)\{13\}\footnotemark[5]& $5.3995\{21\}\{13\}_{\mathrm{2pF}}$\\
186 & 0 & $-1.048(5)\{10\}$\footnotemark[1] &$-1.129\{24\}$& -1.084(6)\{11\}\footnotemark[5]& $5.4069\{20\}\{12\}_{\mathrm{2pF}}$\\
187 & $3/2$ & $-0.993(6)\{10\}$\footnotemark[1] &$-1.070\{23\}$& -1.0253(8)\{93\}\footnotemark[6]& $5.4123\{19\}\{10\}_{\mathrm{2pF}}$\\
187$m$ & $13/2$ & $-1.025(6)\{10\}$\footnotemark[1] &$-1.104\{23\}$& -1.060(7)\{12\}\footnotemark[5]& $5.4091\{20\}\{12\}_{\mathrm{2pF}}$\\
188 & 0 & $-0.930(6)\{10\}$\footnotemark[1] &$-1.002\{22\}$& -0.9602(8)\{87\}\footnotemark[6]& $5.4183\{19\}\{9\}_{\mathrm{2pF}}$\\
189 & $3/2$ & $-0.890(8)\{10\}$\footnotemark[1] &$-0.959\{21\}$& -0.9258(7)\{84\}\footnotemark[6]& $5.4215\{19\}\{9\}_{\mathrm{2pF}}$\\
189$m$ & $13/2$ & $-0.918(8)\{10\}$\footnotemark[1] &$-0.989\{22\}$& -0.950(11)\{14\}\footnotemark[5]& $5.4193\{22\}\{14\}_{\mathrm{2pF}}$\\
190 & 0 & $-0.839(5)\{10\}$\footnotemark[1] &$-0.908\{19\}$& -0.8660(7)\{78\}\footnotemark[6]& $5.4270\{19\}\{9\}_{\mathrm{2pF}}$\\
 191& 3/2 & --- & ---& -0.8404(5)\{76\}\footnotemark[6]& $5.4294\{19\}\{9\}_{\mathrm{2pF}}$\\
 191$m$& 13/2 & $-0.835\{10\}$\footnotemark[2]& $-0.902\{19\}$\footnotemark[7]& -0.8660(5)\{78\}\footnotemark[6]& $5.4270\{19\}\{9\}_{\mathrm{2pF}}$\\
 192& 0 & $-0.757\{14\}$\footnotemark[3] & $-0.816\{18\}$& -0.7838(5)\{71\}\footnotemark[6]& $5.4346\{18\}\{8\}_{\mathrm{2pF}}$\\
 193& 3/2 & --- & ---& -0.7667(4)\{69\}\footnotemark[6]& $5.4361\{18\}\{8\}_{\mathrm{2pF}}$\\
 193$m$& 13/2& $-0.747\{8\}$\footnotemark[2] & $-0.807\{17\}$\footnotemark[7]& -0.7753(4)\{70\}\footnotemark[6]& $5.4353\{18\}\{8\}_{\mathrm{2pF}}$\\
 194& 0 & $-0.682\{13\}$\footnotemark[3] & $-0.735\{15\}$& -0.7059(4)\{63\}\footnotemark[6]& $5.4417\{18\}\{8\}_{\mathrm{2pF}}$\\
 195& 3/2 & --- & ---& -0.6973(2)\{63\}\footnotemark[6]& $5.4425\{18\}\{8\}_{\mathrm{2pF}}$\\
 195$m$& 13/2 & $-0.664\{12\}$\footnotemark[3] & $-0.716\{15\}$\footnotemark[7]& -0.6879(4)\{62\}\footnotemark[6]& $5.4434\{18\}\{8\}_{\mathrm{2pF}}$\\
196 & 0 & $-0.6057\{52\}$\footnotemark[4] &$-0.652\{13\}$& -0.6263(3)\{56\}\footnotemark[6]& $5.4490\{18\}\{7\}_{\mathrm{2pF}}$\\
197 & $3/2$ & $-0.6038\{50\}$\footnotemark[4] &$-0.649\{12\}$& -0.6248(2)\{56\}\footnotemark[6]& $5.4492\{18\}\{7\}_{\mathrm{2pF}}$\\
197$m$ & $13/2$ & $-0.5739\{47\}$\footnotemark[4] &$-0.617\{11\}$& -0.5972(3)\{54\}\footnotemark[6]& $5.4517\{18\}\{7\}_{\mathrm{2pF}}$\\
198 & 0 & $-0.5214\{49\}$\footnotemark[4] &$-0.561\{10\}$& -0.5394(2)\{48\}\footnotemark[6]& $5.4570\{18\}\{7\}_{\mathrm{2pF}}$\\
199 & $3/2$ & $-0.5163\{42\}$\footnotemark[4] &$-0.555\{10\}$& -0.5330(1)\{48\}\footnotemark[6]& $5.4576\{18\}\{7\}_{\mathrm{2pF}}$\\
200 & 0 & $-0.4286\{35\}$\footnotemark[4] &$-0.461\{9\}$& -0.4435(1)\{40\}\footnotemark[6]& $5.4658\{18\}\{6\}_{\mathrm{2pF}}$\\
201 & $5/2$ & $-0.4093\{34\}$\footnotemark[4] &$-0.440\{8\}$& -0.4237(1)\{38\}\footnotemark[6]& $5.4676\{17\}\{6\}_{\mathrm{2pF}}$\\
202 & 0 & $-0.3280\{27\}$\footnotemark[4] &$-0.353\{6\}$& -0.3393(1)\{30\}\footnotemark[6]& $5.4753\{17\}\{6\}_{\mathrm{2pF}}$\\
202$m$ & 9 & $-0.3299\{27\}$\footnotemark[4] &$-0.355\{7\}$& -0.3414(3)\{31\}\footnotemark[5]& $5.4751\{17\}\{6\}_{\mathrm{2pF}}$\\
203 & $5/2$ & $-0.3045\{25\}$\footnotemark[4] &$-0.327\{6\}$& -0.3153(1)\{28\}\footnotemark[6]& $5.4775\{17\}\{6\}_{\mathrm{2pF}}$\\
204 & 0 & $-0.2231\{18\}$\footnotemark[4] &$-0.240\{5\}$& -0.2308(1)\{21\}\footnotemark[6]& $5.4852\{17\}\{5\}_{\mathrm{2pF}}$\\
205 & $5/2$ & $-0.1967\{16\}$\footnotemark[4] &$-0.211\{4\}$& -0.2036(2)\{18\}\footnotemark[5]& $5.4877\{17\}\{5\}_{\mathrm{2pF}}$\\
206 & 0 & $-0.1179\{10\}$\footnotemark[4] &$-0.127\{3\}$& -0.1222(1)\{11\}\footnotemark[6]& $5.4951\{17\}\{5\}_{\mathrm{2pF}}$\\
207 & $1/2$ & $-0.0737\{6\}$\footnotemark[4] &$-0.079\{2\}$& -0.0763(1)\{7\}\footnotemark[6]& $5.4993\{17\}\{5\}_{\mathrm{2pF}}$\\
208 & 0 & 0 &0 & 0 & $5.5062\{17\}\{5\}_{\mathrm{2pF}}$\\
209 & $9/2$ & $0.0937\{9\}$\footnotemark[4] &$0.100\{3\}$& 0.0971(5)\{10\}\footnotemark[5]& $5.5150\{17\}\{5\}_{\mathrm{2pF}}$\\
210 & 0 & $0.2107\{18\}$\footnotemark[4] &$0.226\{5\}$& 0.2184(2)\{19\}\footnotemark[5]& $5.5260\{17\}\{5\}_{\mathrm{2pF}}$\\
211 & $9/2$ & $0.2995\{25\}$\footnotemark[4] &$0.321\{6\}$& 0.3104(3)\{28\}\footnotemark[5]& $5.5343\{17\}\{6\}_{\mathrm{2pF}}$\\
212 & 0 & $0.4144\{38\}$\footnotemark[4] &$0.444\{9\}$& 0.4295(17)\{41\}\footnotemark[5]& $5.5451\{17\}\{6\}_{\mathrm{2pF}}$\\
214 & 0 & $0.6099\{52\}$\footnotemark[4] &$0.653\{11\}$& 0.6322(11)\{57\}\footnotemark[5]& $5.5633\{18\}\{7\}_{\mathrm{2pF}}$\\
\end{tabular}
}
\end{ruledtabular}
\footnotetext{Mean-square charge-radius differences obtained in Refs.~\cite{DeWitte07,seliverstov2009charge} from measured isotope shifts in the 283.3-nm transition and atomic factors from~\cite{Anselment86}. Note that the uncertainties of the atomic factors given in~\cite{Anselment86} can be substantially underestimated (see text).}
\footnotetext{Obtained in~\cite{Dutta1991} from the 723-nm isotope shift.}
\footnotetext{Obtained in~\cite{Dinger1987} from the 723-nm isotope shift. The results were converted from the $^{206}\text{Pb}$ reference to $^{208}\text{Pb}$ by adding the charge-radius differences. The uncertainties for the $^{208}\text{Pb}$--$^{206}\text{Pb}$ and $^{206}\text{Pb}$--$^{A}\text{Pb}$ pairs were added in quadrature.}
\footnotetext{Obtained in~\cite{Anselment86} from the 283.3-nm isotope shift. Note that the uncertainties of the atomic factors given in~\cite{Anselment86} can be substantially underestimated (see text).}
\footnotetext{Obtained using the 283.3-nm IS data from Refs.~\cite{DeWitte07,seliverstov2009charge} for isotopes with $182\leq A\leq190$ and the IS data from Ref.~\cite{Anselment86} for isotopes with $196\leq A\leq214$, together with the factors $F^{283.3\,\mathrm{nm},\mathrm{th}}$ and $k_{\mathrm{MS}}^{283.3\,\mathrm{nm},\mathrm{th}}$ calculated in 
the present work.}
\footnotetext{From 723-nm shifts in Refs.~\cite{Dinger1987} ($^{195\mathrm{m}}$Pb), \cite{Dutta1991} ($^{191\mathrm{m},193\mathrm{m},197\mathrm{m}}$Pb), and \cite{renth2024collinear} (others), using the adopted semiempirical factors.}
\footnotetext[7]{The ground-state assignment of the $A=191$, 193, and 195 data in Ref.~\cite{Fricke2004NuclearCR}, subsequently reproduced in Ref.~\cite{Wasowicz2009Lead}, is incorrect: the original measurements~\cite{Dinger1987,Dutta1991} refer to the $I=13/2$ isomeric states. The corresponding values from Ref.~\cite{Wasowicz2009Lead} are therefore assigned here to $^{191\mathrm{m}}$Pb, $^{193\mathrm{m}}$Pb, and $^{195\mathrm{m}}$Pb.}
\end{table*}
They are compared with previous results, including the widely used data from Refs.~\cite{Anselment86,DeWitte07,seliverstov2009charge} obtained using the atomic factors from Ref.~\cite{Anselment86}, the data from Refs.~\cite{Dinger1987,Dutta1991}, and the recalculated values from Ref.~\cite{Wasowicz2009Lead}.
With the updated factors, the magnitudes of the extracted
$\delta\langle r^2\rangle^{A,208}$ values exceed those obtained
using the atomic factors from Ref.~\cite{Anselment86}
(``Anselment'' values) by approximately 3--4\%, whereas the
relative uncertainty of the ``Anselment'' values is approximately 1\%.
 This comparison suggests that the systematic uncertainties in
Refs.~\cite{Anselment86,DeWitte07,seliverstov2009charge} may have been underestimated.
In particular, the uncertainty of $K(82)$ was not included in the charge-radius uncertainties quoted in Refs.~\cite{Anselment86,DeWitte07,seliverstov2009charge}.
At the same time, the magnitudes of $\delta\langle r^2\rangle$ from Ref.~\cite{Wasowicz2009Lead} exceed our values by approximately 4\%, mainly reflecting the different central values of the field-shift factors, which nevertheless agree within their quoted uncertainties. A more detailed comparison would require additional information on the treatment of the non-optical input data in Ref.~\cite{Wasowicz2009Lead}.
In the earlier studies, different selections of non-optical data were used to calibrate the King-plot analyses, contributing to the scatter of the reported results (see Table~\ref{radius_uni} and Fig.~\ref{fig:f_comparison}).

Absolute root-mean-square charge radii, $R=\langle r^2\rangle^{1/2}$, can be obtained using $R(A)=\sqrt{R^2(^{208}\mathrm{Pb})+\delta\langle r^2\rangle^{A,208}}$. 
Following the recommendation of Sun et al.~\cite{Sun2025PbRadius}, we adopted $R(^{208}\mathrm{Pb})=5.5062(17)$~fm, including its enlarged uncertainty, as the reference radius for determining the absolute radii of the Pb isotopes.
For comparison, we also report alternative total uncertainties obtained using the reference-radius uncertainty of $0.0005$~fm from the two-parameter Fermi (2pF) fit of Sun et al., with all other uncertainty contributions unchanged. The latter choice reduces the total uncertainties of $R$ by factors of approximately 1.4--2.4 for the isotopes considered with $182\leq A\leq195$ and 2.5--3.4 for those with $196\leq A\leq214$.

The absolute radii and both uncertainty estimates are listed in the last column of Table~\ref{radius_uni}.

\section{Conclusions}

We calculated the field-, normal mass-, and specific mass-shift factors for the 283.3-nm and 723-nm transitions in neutral Pb. The calculations were based on relativistic coupled-cluster theory. For the FS factors, we included corrections for higher-order electron correlation, the Breit interaction, and the nuclear charge-distribution model, and estimated the uncertainty due to basis-set incompleteness. For the MS factors, we evaluated basis-set corrections and estimated the uncertainties associated with the basis set and electron correlation. A King-plot analysis anchored by the calculated 283.3-nm factors yields semiempirical 723-nm factors in agreement with the direct calculation. We used these semiempirical factors for the 723-nm transition and the calculated factors for the 283.3-nm transition to reevaluate the available isotope-shift data.
The updated atomic factors change the overall slope of the charge-radius curve.
The estimated electronic-structure contribution to the relative uncertainty in the extracted charge-radius differences is approximately 1\%.
Compared with the previous widely used estimates reported in Ref.~\cite{Anselment86}, the magnitudes of the extracted $\delta\langle r^2\rangle^{A,208}$ values increase by approximately
3--4\%. The comparison suggests that the systematic uncertainties in Ref.~\cite{Anselment86} may have been underestimated. The revised differential charge radii provide a consistent basis for quantitative comparisons with nuclear-structure calculations and with neighboring isotopic chains.

\section{Acknowledgments}
Electronic structure calculations were carried out using computing resources of the federal collective usage center Complex for Simulation and Data Processing for Mega-science Facilities at National Research Centre ``Kurchatov Institute'', http://ckp.nrcki.ru/, and partly using the computing resources of the quantum chemistry laboratory.
The research has been supported by the Russian Science Foundation Grant No. 26-12-00350.

\appendix
\let\normalcolor\relax
\section{THEORETICAL FRAMEWORK AND COMPUTATIONAL DETAILS}
\label{app:theory}

The relativistic electronic-structure treatment is based on the no-pair four-component Hamiltonian
\begin{equation}
\label{EQ:HAMILTONIAN}
H = \Lambda_{+}\left\{
\sum_i\left[c\,\boldsymbol{\alpha}_i\!\cdot\!\mathbf{p}_i
+(\beta_i - 1) c^2+H_{\rm nuc}(i)\right]+V_{ee}
\right\}\Lambda_{+}.
\end{equation}
Here, atomic units are used. The constant $c$ is the speed of light, $\boldsymbol{\alpha}_i$ and $\beta_i$ are Dirac matrices, and $\Lambda_{+}$ projects onto the many-electron subspace constructed from positive-energy DHF spinors. The operator $H_{\rm nuc}$ describes the interaction with the finite nuclear charge distribution. For the Dirac-Coulomb Hamiltonian, $V_{ee}=\sum_{i<j}1/r_{ij}$. Adding the frequency-independent Breit interaction gives the Dirac-Coulomb-Breit Hamiltonian. In the present work, the coupled-cluster calculations used the Dirac-Coulomb Hamiltonian. The Breit contribution was evaluated separately at the open-shell DHF level, as described in Sec.~II.

For each of the three electronic states $s$ involved in the 283.3- and 723-nm transitions, the state-specific single-reference coupled-cluster wave function is written as~\cite{Visscher:96,Bartlett:2007}
\begin{equation}
\label{eq:cc_ansatz}
|\Psi_s\rangle=e^{T_s}|\Phi_s\rangle,
\qquad T_s=T_{1,s}+T_{2,s}+\cdots,
\end{equation}
where $|\Phi_s\rangle$ is the reference determinant and $T_{n,s}$ generates $n$-electron excitations from it.

The reference determinants were constructed using orbitals obtained from a DHF calculation for the closed-shell Pb$^{2+}$ ion. Each reference determinant contains all occupied spinors of its $[\mathrm{Xe}]\,4f^{14}5d^{10}6s^2$ configuration. For the ${}^3P_0$ ground state, the two additional electrons occupy the $6p_{1/2,1/2}$ and $6p_{1/2,-1/2}$ spinors, giving the $(6p_{1/2})^2$ configuration. For the ${}^1D_2$ lower state of the 723-nm transition, they occupy the $6p_{3/2,1/2}$ and $6p_{3/2,3/2}$ spinors. For the ${}^3P_1^{\circ}$ upper state shared by both transitions, they occupy the $6p_{1/2,1/2}$ and $7s_{1/2,1/2}$ spinors. Here, the two subscripts specify $j$ and $m_j$, respectively.

The cluster amplitudes are determined from the projected coupled-cluster equations~\cite{Bartlett:2007}. CCSD includes single and double excitations, while CCSD(T) adds a perturbative correction from triple excitations. CCSDT treats triple excitations iteratively, and CCSDT(Q) adds a perturbative correction from quadruple excitations~\cite{Bartlett:2007,Kallay:6}. The (Q) correction accounts for the leading fifth-order contributions of connected quadruple excitations and selected contributions of sixth and higher orders in many-body perturbation theory~\cite{Bartlett:2007,Kallay:6}.

Following Ref.~\cite{skripnikov2024isotopeQED}, the FS factor is first evaluated using the finite difference
\begin{equation}
\label{F_finite}
F\simeq
\frac{\Delta E(\langle r_0^2\rangle+h)
-\Delta E(\langle r_0^2\rangle-h)}{2h},
\end{equation}
where $\Delta E=E_u-E_l$ is the transition energy,
$\langle r_0^2\rangle=\langle r^2\rangle_{^{208}\mathrm{Pb}}$ is the reference mean-square charge radius, and $h$ is a small change in this quantity. Calculations with $h=0.25$ and $0.50$~fm$^2$ yield the same FS factor to all reported digits. The resulting energy derivative is converted to GHz/fm$^2$ to obtain the FS factor used in Eq.~(\ref{freq}). For the Gaussian nuclear model, the change in the mean-square charge radius is introduced by varying the width of the charge distribution.
For the nuclear-model correction evaluated with the \textsc{hfd} code, the DHF field-shift factor was obtained from the difference between the upper- and lower-state expectation values of $\sum_i\partial H_{\rm nuc}(i)/\partial\langle r^2\rangle$. This procedure was applied to both the Gaussian and Fermi nuclear charge distributions.

The two-parameter Fermi model used in these calculations is defined by
\begin{equation}
 \begin{gathered}
 \rho_{\rm F}(r)=\frac{\rho_0}
 {1+\exp[(r-c_{\rm F})/a]},\\
 4\pi\int_0^\infty r^2\rho_{\rm F}(r)\,\mathrm dr=Z.
 \end{gathered}
 \label{eq:fermi_distribution}
\end{equation}
Here, $r$ is the distance from the nuclear center, and $\rho_0$ normalizes the charge density to $Z$. For the Pb calculations, the surface thickness was fixed at $t=2.30$~fm, corresponding to the diffuseness parameter $a=t/(4\ln 3)$. The half-density radius $c_{\rm F}$ was adjusted to reproduce the chosen root-mean-square charge radius. When evaluating the derivative with respect to $\langle r^2\rangle$, $c_{\rm F}$ was varied while $a$ was kept fixed.

The NMS and SMS factors were obtained analogously using the
mass-independent parts of the operators in Eqs.~(\ref{opNMS})
and~(\ref{opSMS}), with the factor $1/M$ removed.
The operators were rescaled so that derivatives of the transition
energies with respect to their scaling coefficients yielded the
factors directly in $\mathrm{GHz}\,\mathrm{u}$.
They were added separately to the electronic Hamiltonian, and
the derivatives were evaluated using central finite differences
with the scaling coefficients set to $\pm10^{-9}$.
A detailed description of the property-evaluation procedures
is given in Ref.~\cite{skripnikov2024isotopeQED}.

\nocite{Bratzev:77} 

\section*{DATA AVAILABILITY}The data that support the findings of this study are available from the corresponding author upon reasonable request.

\section*{CONFLICTS OF INTEREST}The authors have no conflicts of interest to disclose.


\begin{thebibliography}{52}%
\makeatletter
\providecommand \@ifxundefined [1]{%
 \@ifx{#1\undefined}
}%
\providecommand \@ifnum [1]{%
 \ifnum #1\expandafter \@firstoftwo
 \else \expandafter \@secondoftwo
 \fi
}%
\providecommand \@ifx [1]{%
 \ifx #1\expandafter \@firstoftwo
 \else \expandafter \@secondoftwo
 \fi
}%
\providecommand \natexlab [1]{#1}%
\providecommand \enquote  [1]{``#1''}%
\providecommand \bibnamefont  [1]{#1}%
\providecommand \bibfnamefont [1]{#1}%
\providecommand \citenamefont [1]{#1}%
\providecommand \href@noop [0]{\@secondoftwo}%
\providecommand \href [0]{\begingroup \@sanitize@url \@href}%
\providecommand \@href[1]{\@@startlink{#1}\@@href}%
\providecommand \@@href[1]{\endgroup#1\@@endlink}%
\providecommand \@sanitize@url [0]{\catcode `\\12\catcode `\$12\catcode `\&12\catcode `\#12\catcode `\^12\catcode `\_12\catcode `\%12\relax}%
\providecommand \@@startlink[1]{}%
\providecommand \@@endlink[0]{}%
\providecommand \url  [0]{\begingroup\@sanitize@url \@url }%
\providecommand \@url [1]{\endgroup\@href {#1}{\urlprefix }}%
\providecommand \urlprefix  [0]{URL }%
\providecommand \Eprint [0]{\href }%
\providecommand \doibase [0]{http://dx.doi.org/}%
\providecommand \selectlanguage [0]{\@gobble}%
\providecommand \bibinfo  [0]{\@secondoftwo}%
\providecommand \bibfield  [0]{\@secondoftwo}%
\providecommand \translation [1]{[#1]}%
\providecommand \BibitemOpen [0]{}%
\providecommand \bibitemStop [0]{}%
\providecommand \bibitemNoStop [0]{.\EOS\space}%
\providecommand \EOS [0]{\spacefactor3000\relax}%
\providecommand \BibitemShut  [1]{\csname bibitem#1\endcsname}%
\let\auto@bib@innerbib\@empty
\bibitem [{\citenamefont {Campbell}\ \emph {et~al.}(2016)\citenamefont {Campbell}, \citenamefont {Moore},\ and\ \citenamefont {Pearson}}]{Campbell2016LaserSpectroscopy}%
  \BibitemOpen
  \bibfield  {author} {\bibinfo {author} {\bibfnamefont {P.}~\bibnamefont {Campbell}}, \bibinfo {author} {\bibfnamefont {I.~D.}\ \bibnamefont {Moore}}, \ and\ \bibinfo {author} {\bibfnamefont {M.~R.}\ \bibnamefont {Pearson}},\ }\href {\doibase 10.1016/j.ppnp.2015.09.003} {\bibfield  {journal} {\bibinfo  {journal} {Prog. Part. Nucl. Phys.}\ }\textbf {\bibinfo {volume} {86}},\ \bibinfo {pages} {127} (\bibinfo {year} {2016})}\BibitemShut {NoStop}%
\bibitem [{\citenamefont {Cheal}\ and\ \citenamefont {Flanagan}(2010)}]{0954-3899-37-11-113101}%
  \BibitemOpen
  \bibfield  {author} {\bibinfo {author} {\bibfnamefont {B.}~\bibnamefont {Cheal}}\ and\ \bibinfo {author} {\bibfnamefont {K.~T.}\ \bibnamefont {Flanagan}},\ }\href {\doibase 10.1088/0954-3899/37/11/113101} {\bibfield  {journal} {\bibinfo  {journal} {J. Phys. G: Nucl. Part. Phys.}\ }\textbf {\bibinfo {volume} {37}},\ \bibinfo {pages} {113101} (\bibinfo {year} {2010})}\BibitemShut {NoStop}%
\bibitem [{\citenamefont {King}(1984)}]{king1984isotope}%
  \BibitemOpen
  \bibfield  {author} {\bibinfo {author} {\bibfnamefont {W.~H.}\ \bibnamefont {King}},\ }\href@noop {} {\emph {\bibinfo {title} {Isotope Shifts in Atomic Spectra}}}\ (\bibinfo  {publisher} {Plenum Press},\ \bibinfo {year} {1984})\BibitemShut {NoStop}%
\bibitem [{\citenamefont {Angeli}\ and\ \citenamefont {Marinova}(2013)}]{ANGELI201369}%
  \BibitemOpen
  \bibfield  {author} {\bibinfo {author} {\bibfnamefont {I.}~\bibnamefont {Angeli}}\ and\ \bibinfo {author} {\bibfnamefont {K.}~\bibnamefont {Marinova}},\ }\href {\doibase 10.1016/j.adt.2011.12.006} {\bibfield  {journal} {\bibinfo  {journal} {At. Data Nucl. Data Tables}\ }\textbf {\bibinfo {volume} {99}},\ \bibinfo {pages} {69 } (\bibinfo {year} {2013})}\BibitemShut {NoStop}%
\bibitem [{\citenamefont {Sahoo}\ \emph {et~al.}(2025)\citenamefont {Sahoo}, \citenamefont {Blundell}, \citenamefont {Oleynichenko}, \citenamefont {Garcia~Ruiz}, \citenamefont {Skripnikov},\ and\ \citenamefont {Ohayon}}]{Sahoo2025ISReview}%
  \BibitemOpen
  \bibfield  {author} {\bibinfo {author} {\bibfnamefont {B.~K.}\ \bibnamefont {Sahoo}}, \bibinfo {author} {\bibfnamefont {S.}~\bibnamefont {Blundell}}, \bibinfo {author} {\bibfnamefont {A.~V.}\ \bibnamefont {Oleynichenko}}, \bibinfo {author} {\bibfnamefont {R.~F.}\ \bibnamefont {Garcia~Ruiz}}, \bibinfo {author} {\bibfnamefont {L.~V.}\ \bibnamefont {Skripnikov}}, \ and\ \bibinfo {author} {\bibfnamefont {B.}~\bibnamefont {Ohayon}},\ }\href {\doibase 10.1088/1361-6455/adacc1} {\bibfield  {journal} {\bibinfo  {journal} {J. Phys. B: At. Mol. Opt. Phys.}\ }\textbf {\bibinfo {volume} {58}},\ \bibinfo {pages} {042001} (\bibinfo {year} {2025})}\BibitemShut {NoStop}%
\bibitem [{\citenamefont {Skripnikov}\ \emph {et~al.}(2024)\citenamefont {Skripnikov}, \citenamefont {Prosnyak}, \citenamefont {Malyshev}, \citenamefont {Athanasakis-Kaklamanakis}, \citenamefont {Brinson}, \citenamefont {Minamisono}, \citenamefont {Cruz}, \citenamefont {Reilly}, \citenamefont {Rickey},\ and\ \citenamefont {Ruiz}}]{skripnikov2024isotopeQED}%
  \BibitemOpen
  \bibfield  {author} {\bibinfo {author} {\bibfnamefont {L.~V.}\ \bibnamefont {Skripnikov}}, \bibinfo {author} {\bibfnamefont {S.~D.}\ \bibnamefont {Prosnyak}}, \bibinfo {author} {\bibfnamefont {A.~V.}\ \bibnamefont {Malyshev}}, \bibinfo {author} {\bibfnamefont {M.}~\bibnamefont {Athanasakis-Kaklamanakis}}, \bibinfo {author} {\bibfnamefont {A.~J.}\ \bibnamefont {Brinson}}, \bibinfo {author} {\bibfnamefont {K.}~\bibnamefont {Minamisono}}, \bibinfo {author} {\bibfnamefont {F.~C.~P.}\ \bibnamefont {Cruz}}, \bibinfo {author} {\bibfnamefont {J.~R.}\ \bibnamefont {Reilly}}, \bibinfo {author} {\bibfnamefont {B.~J.}\ \bibnamefont {Rickey}}, \ and\ \bibinfo {author} {\bibfnamefont {R.~F.~G.}\ \bibnamefont {Ruiz}},\ }\href {\doibase 10.1103/PhysRevA.110.012807} {\bibfield  {journal} {\bibinfo  {journal} {Phys. Rev. A}\ }\textbf {\bibinfo {volume} {110}},\ \bibinfo {pages} {012807} (\bibinfo {year} {2024})}\BibitemShut {NoStop}%
\bibitem [{\citenamefont {Yang}\ \emph {et~al.}(2023)\citenamefont {Yang}, \citenamefont {Wang}, \citenamefont {Wilkins},\ and\ \citenamefont {Garcia~Ruiz}}]{Yang2022_exotic}%
  \BibitemOpen
  \bibfield  {author} {\bibinfo {author} {\bibfnamefont {X.~F.}\ \bibnamefont {Yang}}, \bibinfo {author} {\bibfnamefont {S.~J.}\ \bibnamefont {Wang}}, \bibinfo {author} {\bibfnamefont {S.~G.}\ \bibnamefont {Wilkins}}, \ and\ \bibinfo {author} {\bibfnamefont {R.~F.}\ \bibnamefont {Garcia~Ruiz}},\ }\href {\doibase 10.1016/j.ppnp.2022.104005} {\bibfield  {journal} {\bibinfo  {journal} {Prog. Part. Nucl. Phys.}\ }\textbf {\bibinfo {volume} {129}},\ \bibinfo {pages} {104005} (\bibinfo {year} {2023})}\BibitemShut {NoStop}%
\bibitem [{\citenamefont {Renth}(2024)}]{renth2024collinear}%
  \BibitemOpen
  \bibfield  {author} {\bibinfo {author} {\bibfnamefont {L.}~\bibnamefont {Renth}},\ }\emph {\bibinfo {title} {Collinear Laser Spectroscopy of Magic Lead and Mid-Shell Palladium Isotopes}},\ \href {\doibase 10.26083/tuprints-00028151} {Ph.D. thesis},\ \bibinfo  {school} {Technical University of Darmstadt} (\bibinfo {year} {2024})\BibitemShut {NoStop}%
\bibitem [{\citenamefont {Perera}\ \emph {et~al.}(2021)\citenamefont {Perera}, \citenamefont {Afanasjev},\ and\ \citenamefont {Ring}}]{Perera2021}%
  \BibitemOpen
  \bibfield  {author} {\bibinfo {author} {\bibfnamefont {U.~C.}\ \bibnamefont {Perera}}, \bibinfo {author} {\bibfnamefont {A.~V.}\ \bibnamefont {Afanasjev}}, \ and\ \bibinfo {author} {\bibfnamefont {P.}~\bibnamefont {Ring}},\ }\href {\doibase 10.1103/PhysRevC.104.064313} {\bibfield  {journal} {\bibinfo  {journal} {Phys. Rev. C}\ }\textbf {\bibinfo {volume} {104}},\ \bibinfo {pages} {064313} (\bibinfo {year} {2021})}\BibitemShut {NoStop}%
\bibitem [{\citenamefont {Nakada}\ and\ \citenamefont {Inakura}(2015)}]{Nakada2015}%
  \BibitemOpen
  \bibfield  {author} {\bibinfo {author} {\bibfnamefont {H.}~\bibnamefont {Nakada}}\ and\ \bibinfo {author} {\bibfnamefont {T.}~\bibnamefont {Inakura}},\ }\href {\doibase 10.1103/PhysRevC.91.021302} {\bibfield  {journal} {\bibinfo  {journal} {Phys. Rev. C}\ }\textbf {\bibinfo {volume} {91}},\ \bibinfo {pages} {021302(R)} (\bibinfo {year} {2015})}\BibitemShut {NoStop}%
\bibitem [{\citenamefont {Anselment}\ \emph {et~al.}(1986)\citenamefont {Anselment}, \citenamefont {Faubel}, \citenamefont {G{\"o}ring}, \citenamefont {Hanser}, \citenamefont {Meisel}, \citenamefont {Rebel},\ and\ \citenamefont {Schatz}}]{Anselment86}%
  \BibitemOpen
  \bibfield  {author} {\bibinfo {author} {\bibfnamefont {M.}~\bibnamefont {Anselment}}, \bibinfo {author} {\bibfnamefont {W.}~\bibnamefont {Faubel}}, \bibinfo {author} {\bibfnamefont {S.}~\bibnamefont {G{\"o}ring}}, \bibinfo {author} {\bibfnamefont {A.}~\bibnamefont {Hanser}}, \bibinfo {author} {\bibfnamefont {G.}~\bibnamefont {Meisel}}, \bibinfo {author} {\bibfnamefont {H.}~\bibnamefont {Rebel}}, \ and\ \bibinfo {author} {\bibfnamefont {G.}~\bibnamefont {Schatz}},\ }\href {\doibase 10.1016/0375-9474(86)90071-0} {\bibfield  {journal} {\bibinfo  {journal} {Nucl. Phys. A}\ }\textbf {\bibinfo {volume} {451}},\ \bibinfo {pages} {471} (\bibinfo {year} {1986})}\BibitemShut {NoStop}%
\bibitem [{\citenamefont {Andreyev}\ \emph {et~al.}(2000)\citenamefont {Andreyev}, \citenamefont {Huyse}, \citenamefont {Van~Duppen}, \citenamefont {Weissman} \emph {et~al.}}]{Andreyev2000}%
  \BibitemOpen
  \bibfield  {author} {\bibinfo {author} {\bibfnamefont {A.~N.}\ \bibnamefont {Andreyev}}, \bibinfo {author} {\bibfnamefont {M.}~\bibnamefont {Huyse}}, \bibinfo {author} {\bibfnamefont {P.}~\bibnamefont {Van~Duppen}}, \bibinfo {author} {\bibfnamefont {L.}~\bibnamefont {Weissman}},  \emph {et~al.},\ }\href {\doibase 10.1038/35013012} {\bibfield  {journal} {\bibinfo  {journal} {Nature}\ }\textbf {\bibinfo {volume} {405}},\ \bibinfo {pages} {430} (\bibinfo {year} {2000})}\BibitemShut {NoStop}%
\bibitem [{\citenamefont {De~Witte}\ \emph {et~al.}(2007)\citenamefont {De~Witte}, \citenamefont {Andreyev}, \citenamefont {Barr\'e}, \citenamefont {Bender}, \citenamefont {Cocolios}, \citenamefont {Dean}, \citenamefont {Fedorov}, \citenamefont {Fedoseyev}, \citenamefont {Fraile}, \citenamefont {Franchoo}, \citenamefont {Hellemans}, \citenamefont {Heenen}, \citenamefont {Heyde}, \citenamefont {Huber}, \citenamefont {Huyse}, \citenamefont {Jeppessen}, \citenamefont {K\"oster}, \citenamefont {Kunz}, \citenamefont {Lesher}, \citenamefont {Marsh}, \citenamefont {Mukha}, \citenamefont {Roussi\`ere}, \citenamefont {Sauvage}, \citenamefont {Seliverstov}, \citenamefont {Stefanescu}, \citenamefont {Tengborn}, \citenamefont {Van~de Vel}, \citenamefont {Van~de Walle}, \citenamefont {Van~Duppen},\ and\ \citenamefont {Volkov}}]{DeWitte07}%
  \BibitemOpen
  \bibfield  {author} {\bibinfo {author} {\bibfnamefont {H.}~\bibnamefont {De~Witte}}, \bibinfo {author} {\bibfnamefont {A.~N.}\ \bibnamefont {Andreyev}}, \bibinfo {author} {\bibfnamefont {N.}~\bibnamefont {Barr\'e}}, \bibinfo {author} {\bibfnamefont {M.}~\bibnamefont {Bender}}, \bibinfo {author} {\bibfnamefont {T.~E.}\ \bibnamefont {Cocolios}}, \bibinfo {author} {\bibfnamefont {S.}~\bibnamefont {Dean}}, \bibinfo {author} {\bibfnamefont {D.}~\bibnamefont {Fedorov}}, \bibinfo {author} {\bibfnamefont {V.~N.}\ \bibnamefont {Fedoseyev}}, \bibinfo {author} {\bibfnamefont {L.~M.}\ \bibnamefont {Fraile}}, \bibinfo {author} {\bibfnamefont {S.}~\bibnamefont {Franchoo}}, \bibinfo {author} {\bibfnamefont {V.}~\bibnamefont {Hellemans}}, \bibinfo {author} {\bibfnamefont {P.~H.}\ \bibnamefont {Heenen}}, \bibinfo {author} {\bibfnamefont {K.}~\bibnamefont {Heyde}}, \bibinfo {author} {\bibfnamefont {G.}~\bibnamefont {Huber}}, \bibinfo {author} {\bibfnamefont {M.}~\bibnamefont {Huyse}}, \bibinfo {author} {\bibfnamefont
  {H.}~\bibnamefont {Jeppessen}}, \bibinfo {author} {\bibfnamefont {U.}~\bibnamefont {K\"oster}}, \bibinfo {author} {\bibfnamefont {P.}~\bibnamefont {Kunz}}, \bibinfo {author} {\bibfnamefont {S.~R.}\ \bibnamefont {Lesher}}, \bibinfo {author} {\bibfnamefont {B.~A.}\ \bibnamefont {Marsh}}, \bibinfo {author} {\bibfnamefont {I.}~\bibnamefont {Mukha}}, \bibinfo {author} {\bibfnamefont {B.}~\bibnamefont {Roussi\`ere}}, \bibinfo {author} {\bibfnamefont {J.}~\bibnamefont {Sauvage}}, \bibinfo {author} {\bibfnamefont {M.}~\bibnamefont {Seliverstov}}, \bibinfo {author} {\bibfnamefont {I.}~\bibnamefont {Stefanescu}}, \bibinfo {author} {\bibfnamefont {E.}~\bibnamefont {Tengborn}}, \bibinfo {author} {\bibfnamefont {K.}~\bibnamefont {Van~de Vel}}, \bibinfo {author} {\bibfnamefont {J.}~\bibnamefont {Van~de Walle}}, \bibinfo {author} {\bibfnamefont {P.}~\bibnamefont {Van~Duppen}}, \ and\ \bibinfo {author} {\bibfnamefont {Y.}~\bibnamefont {Volkov}},\ }\href {https://doi.org/10.1103/PhysRevLett.98.112502} {\bibfield  {journal}
  {\bibinfo  {journal} {Phys. Rev. Lett.}\ }\textbf {\bibinfo {volume} {98}},\ \bibinfo {pages} {112502} (\bibinfo {year} {2007})}\BibitemShut {NoStop}%
\bibitem [{\citenamefont {Seliverstov}\ \emph {et~al.}(2009)\citenamefont {Seliverstov}, \citenamefont {Andreyev}, \citenamefont {Barr{\'e}}, \citenamefont {Barzakh}, \citenamefont {Dean}, \citenamefont {De~Witte}, \citenamefont {Fedorov}, \citenamefont {Fedoseyev}, \citenamefont {Fraile}, \citenamefont {Franchoo} \emph {et~al.}}]{seliverstov2009charge}%
  \BibitemOpen
  \bibfield  {author} {\bibinfo {author} {\bibfnamefont {M.~D.}\ \bibnamefont {Seliverstov}}, \bibinfo {author} {\bibfnamefont {A.}~\bibnamefont {Andreyev}}, \bibinfo {author} {\bibfnamefont {N.}~\bibnamefont {Barr{\'e}}}, \bibinfo {author} {\bibfnamefont {A.}~\bibnamefont {Barzakh}}, \bibinfo {author} {\bibfnamefont {S.}~\bibnamefont {Dean}}, \bibinfo {author} {\bibfnamefont {H.}~\bibnamefont {De~Witte}}, \bibinfo {author} {\bibfnamefont {D.}~\bibnamefont {Fedorov}}, \bibinfo {author} {\bibfnamefont {V.}~\bibnamefont {Fedoseyev}}, \bibinfo {author} {\bibfnamefont {L.}~\bibnamefont {Fraile}}, \bibinfo {author} {\bibfnamefont {S.}~\bibnamefont {Franchoo}},  \emph {et~al.},\ }\href {\doibase 10.1140/epja/i2009-10817-3} {\bibfield  {journal} {\bibinfo  {journal} {Eur. Phys. J. A}\ }\textbf {\bibinfo {volume} {41}},\ \bibinfo {pages} {315} (\bibinfo {year} {2009})}\BibitemShut {NoStop}%
\bibitem [{\citenamefont {Penyazkov}\ \emph {et~al.}(2023)\citenamefont {Penyazkov}, \citenamefont {Prosnyak}, \citenamefont {Barzakh},\ and\ \citenamefont {Skripnikov}}]{Penyazkov:2023}%
  \BibitemOpen
  \bibfield  {author} {\bibinfo {author} {\bibfnamefont {G.}~\bibnamefont {Penyazkov}}, \bibinfo {author} {\bibfnamefont {S.~D.}\ \bibnamefont {Prosnyak}}, \bibinfo {author} {\bibfnamefont {A.~E.}\ \bibnamefont {Barzakh}}, \ and\ \bibinfo {author} {\bibfnamefont {L.~V.}\ \bibnamefont {Skripnikov}},\ }\href {\doibase 10.1063/5.0142202} {\bibfield  {journal} {\bibinfo  {journal} {J. Chem. Phys.}\ }\textbf {\bibinfo {volume} {158}},\ \bibinfo {pages} {114110} (\bibinfo {year} {2023})}\BibitemShut {NoStop}%
\bibitem [{\citenamefont {Sun}\ \emph {et~al.}(2025)\citenamefont {Sun}, \citenamefont {Beyer}, \citenamefont {Mandrykina}, \citenamefont {Valuev}, \citenamefont {Keitel},\ and\ \citenamefont {Oreshkina}}]{Sun2025PbRadius}%
  \BibitemOpen
  \bibfield  {author} {\bibinfo {author} {\bibfnamefont {Z.}~\bibnamefont {Sun}}, \bibinfo {author} {\bibfnamefont {K.~A.}\ \bibnamefont {Beyer}}, \bibinfo {author} {\bibfnamefont {Z.~A.}\ \bibnamefont {Mandrykina}}, \bibinfo {author} {\bibfnamefont {I.~A.}\ \bibnamefont {Valuev}}, \bibinfo {author} {\bibfnamefont {C.~H.}\ \bibnamefont {Keitel}}, \ and\ \bibinfo {author} {\bibfnamefont {N.~S.}\ \bibnamefont {Oreshkina}},\ }\href {\doibase 10.1103/h3xz-xdxr} {\bibfield  {journal} {\bibinfo  {journal} {Phys. Rev. Lett.}\ }\textbf {\bibinfo {volume} {135}},\ \bibinfo {pages} {163002} (\bibinfo {year} {2025})}\BibitemShut {NoStop}%
\bibitem [{\citenamefont {Yerokhin}\ and\ \citenamefont {Ohayon}(2026)}]{YerokhinOhayon2026}%
  \BibitemOpen
  \bibfield  {author} {\bibinfo {author} {\bibfnamefont {V.~A.}\ \bibnamefont {Yerokhin}}\ and\ \bibinfo {author} {\bibfnamefont {B.}~\bibnamefont {Ohayon}},\ }\href {\doibase 10.1103/71d6-w383} {\bibfield  {journal} {\bibinfo  {journal} {Phys. Rev. A}\ }\textbf {\bibinfo {volume} {113}},\ \bibinfo {pages} {012804} (\bibinfo {year} {2026})}\BibitemShut {NoStop}%
\bibitem [{\citenamefont {Thompson}\ \emph {et~al.}(1983)\citenamefont {Thompson}, \citenamefont {Anselment}, \citenamefont {Bekk}, \citenamefont {G\"oring}, \citenamefont {Hanser}, \citenamefont {Meisel}, \citenamefont {Rebel}, \citenamefont {Schatz},\ and\ \citenamefont {Brown}}]{Thompson1983}%
  \BibitemOpen
  \bibfield  {author} {\bibinfo {author} {\bibfnamefont {R.~C.}\ \bibnamefont {Thompson}}, \bibinfo {author} {\bibfnamefont {M.}~\bibnamefont {Anselment}}, \bibinfo {author} {\bibfnamefont {K.}~\bibnamefont {Bekk}}, \bibinfo {author} {\bibfnamefont {S.}~\bibnamefont {G\"oring}}, \bibinfo {author} {\bibfnamefont {A.}~\bibnamefont {Hanser}}, \bibinfo {author} {\bibfnamefont {G.}~\bibnamefont {Meisel}}, \bibinfo {author} {\bibfnamefont {H.}~\bibnamefont {Rebel}}, \bibinfo {author} {\bibfnamefont {G.}~\bibnamefont {Schatz}}, \ and\ \bibinfo {author} {\bibfnamefont {B.~A.}\ \bibnamefont {Brown}},\ }\href {\doibase 10.1088/0305-4616/9/4/010} {\bibfield  {journal} {\bibinfo  {journal} {J. Phys. G: Nucl. Phys.}\ }\textbf {\bibinfo {volume} {9}},\ \bibinfo {pages} {443} (\bibinfo {year} {1983})}\BibitemShut {NoStop}%
\bibitem [{\citenamefont {Dinger}\ \emph {et~al.}(1987)\citenamefont {Dinger}, \citenamefont {Eberz}, \citenamefont {Huber}, \citenamefont {Menges}, \citenamefont {Schr\"oder}, \citenamefont {Kirchner}, \citenamefont {Klepper}, \citenamefont {K\"uhl}, \citenamefont {Marx},\ and\ \citenamefont {Sprouse}}]{Dinger1987}%
  \BibitemOpen
  \bibfield  {author} {\bibinfo {author} {\bibfnamefont {U.}~\bibnamefont {Dinger}}, \bibinfo {author} {\bibfnamefont {J.}~\bibnamefont {Eberz}}, \bibinfo {author} {\bibfnamefont {G.}~\bibnamefont {Huber}}, \bibinfo {author} {\bibfnamefont {R.}~\bibnamefont {Menges}}, \bibinfo {author} {\bibfnamefont {S.}~\bibnamefont {Schr\"oder}}, \bibinfo {author} {\bibfnamefont {R.}~\bibnamefont {Kirchner}}, \bibinfo {author} {\bibfnamefont {O.}~\bibnamefont {Klepper}}, \bibinfo {author} {\bibfnamefont {T.}~\bibnamefont {K\"uhl}}, \bibinfo {author} {\bibfnamefont {D.}~\bibnamefont {Marx}}, \ and\ \bibinfo {author} {\bibfnamefont {G.~D.}\ \bibnamefont {Sprouse}},\ }\href {\doibase 10.1007/BF01290669} {\bibfield  {journal} {\bibinfo  {journal} {Z. Phys. A}\ }\textbf {\bibinfo {volume} {328}},\ \bibinfo {pages} {253} (\bibinfo {year} {1987})}\BibitemShut {NoStop}%
\bibitem [{\citenamefont {Dutta}\ \emph {et~al.}(1991)\citenamefont {Dutta}, \citenamefont {Kirchner}, \citenamefont {Klepper}, \citenamefont {K\"uhl}, \citenamefont {Marx}, \citenamefont {Sprouse}, \citenamefont {Menges}, \citenamefont {Dinger}, \citenamefont {Huber},\ and\ \citenamefont {Schr\"oder}}]{Dutta1991}%
  \BibitemOpen
  \bibfield  {author} {\bibinfo {author} {\bibfnamefont {S.~B.}\ \bibnamefont {Dutta}}, \bibinfo {author} {\bibfnamefont {R.}~\bibnamefont {Kirchner}}, \bibinfo {author} {\bibfnamefont {O.}~\bibnamefont {Klepper}}, \bibinfo {author} {\bibfnamefont {T.~U.}\ \bibnamefont {K\"uhl}}, \bibinfo {author} {\bibfnamefont {D.}~\bibnamefont {Marx}}, \bibinfo {author} {\bibfnamefont {G.~D.}\ \bibnamefont {Sprouse}}, \bibinfo {author} {\bibfnamefont {R.}~\bibnamefont {Menges}}, \bibinfo {author} {\bibfnamefont {U.}~\bibnamefont {Dinger}}, \bibinfo {author} {\bibfnamefont {G.}~\bibnamefont {Huber}}, \ and\ \bibinfo {author} {\bibfnamefont {S.}~\bibnamefont {Schr\"oder}},\ }\href {\doibase 10.1007/BF01281272} {\bibfield  {journal} {\bibinfo  {journal} {Z. Phys. A}\ }\textbf {\bibinfo {volume} {341}},\ \bibinfo {pages} {39} (\bibinfo {year} {1991})}\BibitemShut {NoStop}%
\bibitem [{\citenamefont {King}\ and\ \citenamefont {Wilson}(1985)}]{KingWilson1985}%
  \BibitemOpen
  \bibfield  {author} {\bibinfo {author} {\bibfnamefont {W.~H.}\ \bibnamefont {King}}\ and\ \bibinfo {author} {\bibfnamefont {M.}~\bibnamefont {Wilson}},\ }\href {\doibase 10.1088/0305-4616/11/3/004} {\bibfield  {journal} {\bibinfo  {journal} {J. Phys. G: Nucl. Phys.}\ }\textbf {\bibinfo {volume} {11}},\ \bibinfo {pages} {L43} (\bibinfo {year} {1985})}\BibitemShut {NoStop}%
\bibitem [{\citenamefont {Fricke}\ \emph {et~al.}(1995)\citenamefont {Fricke}, \citenamefont {Bernhardt}, \citenamefont {Heilig}, \citenamefont {Schaller}, \citenamefont {Schellenberg}, \citenamefont {Shera},\ and\ \citenamefont {de Jager}}]{fricke1995nuclear}%
  \BibitemOpen
  \bibfield  {author} {\bibinfo {author} {\bibfnamefont {G.}~\bibnamefont {Fricke}}, \bibinfo {author} {\bibfnamefont {C.}~\bibnamefont {Bernhardt}}, \bibinfo {author} {\bibfnamefont {K.}~\bibnamefont {Heilig}}, \bibinfo {author} {\bibfnamefont {L.}~\bibnamefont {Schaller}}, \bibinfo {author} {\bibfnamefont {L. A.}~\bibnamefont {Schellenberg}}, \bibinfo {author} {\bibfnamefont {E. B.}~\bibnamefont {Shera}}, \ and\ \bibinfo {author} {\bibfnamefont {C. W.}~\bibnamefont {de Jager}},\ }\href {\doibase 10.1006/adnd.1995.1007} {\bibfield  {journal} {\bibinfo  {journal} {At.\ Data Nucl.\ Data Tables}\ }\textbf {\bibinfo {volume} {60}},\ \bibinfo {pages} {177} (\bibinfo {year} {1995})}\BibitemShut {NoStop}%
\bibitem [{\citenamefont {Fricke}\ and\ \citenamefont {Heilig}(2004)}]{Fricke2004NuclearCR}%
  \BibitemOpen
  \bibfield  {author} {\bibinfo {author} {\bibfnamefont {G.}~\bibnamefont {Fricke}}\ and\ \bibinfo {author} {\bibfnamefont {K.}~\bibnamefont {Heilig}},\ }\href@noop {} {\emph {\bibinfo {title} {Nuclear Charge Radii}}}\ (\bibinfo  {publisher} {Springer, Berlin},\ \bibinfo {year} {2004})\BibitemShut {NoStop}%
\bibitem [{\citenamefont {Wasowicz}(2009)}]{Wasowicz2009Lead}%
  \BibitemOpen
  \bibfield  {author} {\bibinfo {author} {\bibfnamefont {T.~J.}\ \bibnamefont {Wasowicz}},\ }\href {\doibase 10.1140/epjd/e2009-00133-6} {\bibfield  {journal} {\bibinfo  {journal} {Eur. Phys. J. D}\ }\textbf {\bibinfo {volume} {53}},\ \bibinfo {pages} {263} (\bibinfo {year} {2009})}\BibitemShut {NoStop}%
\bibitem [{\citenamefont {Torbohm}\ \emph {et~al.}(1985)\citenamefont {Torbohm}, \citenamefont {Fricke},\ and\ \citenamefont {Ros\'en}}]{Torbohm1985}%
  \BibitemOpen
  \bibfield  {author} {\bibinfo {author} {\bibfnamefont {G.}~\bibnamefont {Torbohm}}, \bibinfo {author} {\bibfnamefont {B.}~\bibnamefont {Fricke}}, \ and\ \bibinfo {author} {\bibfnamefont {A.}~\bibnamefont {Ros\'en}},\ }\href {\doibase 10.1103/PhysRevA.31.2038} {\bibfield  {journal} {\bibinfo  {journal} {Phys. Rev. A}\ }\textbf {\bibinfo {volume} {31}},\ \bibinfo {pages} {2038} (\bibinfo {year} {1985})}\BibitemShut {NoStop}%
\bibitem [{\citenamefont {Zubova}\ \emph {et~al.}(2014)\citenamefont {Zubova}, \citenamefont {Kozhedub}, \citenamefont {Shabaev}, \citenamefont {Tupitsyn}, \citenamefont {Volotka}, \citenamefont {Plunien}, \citenamefont {Brandau},\ and\ \citenamefont {St\"ohlker}}]{Zubova:2014}%
  \BibitemOpen
  \bibfield  {author} {\bibinfo {author} {\bibfnamefont {N.~A.}\ \bibnamefont {Zubova}}, \bibinfo {author} {\bibfnamefont {Y.~S.}\ \bibnamefont {Kozhedub}}, \bibinfo {author} {\bibfnamefont {V.~M.}\ \bibnamefont {Shabaev}}, \bibinfo {author} {\bibfnamefont {I.~I.}\ \bibnamefont {Tupitsyn}}, \bibinfo {author} {\bibfnamefont {A.~V.}\ \bibnamefont {Volotka}}, \bibinfo {author} {\bibfnamefont {G.}~\bibnamefont {Plunien}}, \bibinfo {author} {\bibfnamefont {C.}~\bibnamefont {Brandau}}, \ and\ \bibinfo {author} {\bibfnamefont {T.}~\bibnamefont {St\"ohlker}},\ }\href {\doibase 10.1103/PhysRevA.90.062512} {\bibfield  {journal} {\bibinfo  {journal} {Phys. Rev. A}\ }\textbf {\bibinfo {volume} {90}},\ \bibinfo {pages} {062512} (\bibinfo {year} {2014})}\BibitemShut {NoStop}%
\bibitem [{\citenamefont {Wansbeek}\ \emph {et~al.}(2012)\citenamefont {Wansbeek}, \citenamefont {Schlesser}, \citenamefont {Sahoo}, \citenamefont {Dieperink}, \citenamefont {Onderwater},\ and\ \citenamefont {Timmermans}}]{Wansbeek2012}%
  \BibitemOpen
  \bibfield  {author} {\bibinfo {author} {\bibfnamefont {L.~W.}\ \bibnamefont {Wansbeek}}, \bibinfo {author} {\bibfnamefont {S.}~\bibnamefont {Schlesser}}, \bibinfo {author} {\bibfnamefont {B.~K.}\ \bibnamefont {Sahoo}}, \bibinfo {author} {\bibfnamefont {A.~E.~L.}\ \bibnamefont {Dieperink}}, \bibinfo {author} {\bibfnamefont {C.~J.~G.}\ \bibnamefont {Onderwater}}, \ and\ \bibinfo {author} {\bibfnamefont {R.~G.~E.}\ \bibnamefont {Timmermans}},\ }\href {\doibase 10.1103/PhysRevC.86.015503} {\bibfield  {journal} {\bibinfo  {journal} {Phys. Rev. C}\ }\textbf {\bibinfo {volume} {86}},\ \bibinfo {pages} {015503} (\bibinfo {year} {2012})}\BibitemShut {NoStop}%
\bibitem [{\citenamefont {Shabaev}(1985)}]{shabaev1985mass}%
  \BibitemOpen
  \bibfield  {author} {\bibinfo {author} {\bibfnamefont {V.~M.}\ \bibnamefont {Shabaev}},\ }\href@noop {} {\bibfield  {journal} {\bibinfo  {journal} {Theor. Math. Phys.}\ }\textbf {\bibinfo {volume} {63}},\ \bibinfo {pages} {588} (\bibinfo {year} {1985})}\BibitemShut {NoStop}%
\bibitem [{\citenamefont {Palmer}(1987)}]{palmer1987reformulation}%
  \BibitemOpen
  \bibfield  {author} {\bibinfo {author} {\bibfnamefont {C.~W.~P.}\ \bibnamefont {Palmer}},\ }\href {\doibase 10.1088/0022-3700/20/22/011} {\bibfield  {journal} {\bibinfo  {journal} {J. Phys. B: At. Mol. Phys.}\ }\textbf {\bibinfo {volume} {20}},\ \bibinfo {pages} {5987} (\bibinfo {year} {1987})}\BibitemShut {NoStop}%
\bibitem [{\citenamefont {Shabaev}(1988)}]{shabaev1988nucl}%
  \BibitemOpen
  \bibfield  {author} {\bibinfo {author} {\bibfnamefont {V.~M.}\ \bibnamefont {Shabaev}},\ }\href@noop {} {\bibfield  {journal} {\bibinfo  {journal} {Sov. J. Nucl. Phys.}\ }\textbf {\bibinfo {volume} {47}},\ \bibinfo {pages} {69} (\bibinfo {year} {1988})}\BibitemShut {NoStop}%
\bibitem [{\citenamefont {Shabaev}\ and\ \citenamefont {Artemyev}(1994)}]{shabaev1994relativistic}%
  \BibitemOpen
  \bibfield  {author} {\bibinfo {author} {\bibfnamefont {V. M.}~\bibnamefont {Shabaev}}\ and\ \bibinfo {author} {\bibfnamefont {A. N.}~\bibnamefont {Artemyev}},\ }\href {\doibase 10.1088/0953-4075/27/7/006} {\bibfield  {journal} {\bibinfo  {journal} {J. Phys. B: At. Mol. Opt. Phys.}\ }\textbf {\bibinfo {volume} {27}},\ \bibinfo {pages} {1307} (\bibinfo {year} {1994})}\BibitemShut {NoStop}%
\bibitem [{\citenamefont {Visscher}(1996)}]{Visscher:96}%
  \BibitemOpen
  \bibfield  {author} {\bibinfo {author} {\bibfnamefont {L.}~\bibnamefont {Visscher}},\ }\href@noop {} {\bibfield  {journal} {\bibinfo  {journal} {Chem.\ Phys.\ Lett.}\ }\textbf {\bibinfo {volume} {253}},\ \bibinfo {pages} {20} (\bibinfo {year} {1996})}\BibitemShut {NoStop}%
\bibitem [{\citenamefont {Skripnikov}\ and\ \citenamefont {Titov}(2015)}]{skripnikov2015theoreticalThF}%
  \BibitemOpen
  \bibfield  {author} {\bibinfo {author} {\bibfnamefont {L.}~\bibnamefont {Skripnikov}}\ and\ \bibinfo {author} {\bibfnamefont {A.}~\bibnamefont {Titov}},\ }\href {\doibase 10.1103/PhysRevA.91.042504} {\bibfield  {journal} {\bibinfo  {journal} {Phys. Rev. A}\ }\textbf {\bibinfo {volume} {91}},\ \bibinfo {pages} {042504} (\bibinfo {year} {2015})}\BibitemShut {NoStop}%
\bibitem [{\citenamefont {Skripnikov}\ \emph {et~al.}(2017)\citenamefont {Skripnikov}, \citenamefont {Maison},\ and\ \citenamefont {Mosyagin}}]{Skripnikov:17a}%
  \BibitemOpen
  \bibfield  {author} {\bibinfo {author} {\bibfnamefont {L.~V.}\ \bibnamefont {Skripnikov}}, \bibinfo {author} {\bibfnamefont {D.~E.}\ \bibnamefont {Maison}}, \ and\ \bibinfo {author} {\bibfnamefont {N.~S.}\ \bibnamefont {Mosyagin}},\ }\href {\doibase 10.1103/PhysRevA.95.022507} {\bibfield  {journal} {\bibinfo  {journal} {Phys. Rev. A}\ }\textbf {\bibinfo {volume} {95}},\ \bibinfo {pages} {022507} (\bibinfo {year} {2017})}\BibitemShut {NoStop}%
\bibitem [{\citenamefont {Dyall}(2006)}]{Dyall:06}%
  \BibitemOpen
  \bibfield  {author} {\bibinfo {author} {\bibfnamefont {K.~G.}\ \bibnamefont {Dyall}},\ }\href {\doibase 10.1007/s00214-006-0126-0} {\bibfield  {journal} {\bibinfo  {journal} {Theor. Chem. Acc.}\ }\textbf {\bibinfo {volume} {115}},\ \bibinfo {pages} {441} (\bibinfo {year} {2006})}\BibitemShut {NoStop}%
\bibitem [{\citenamefont {Dyall}(2012)}]{Dyall:12}%
  \BibitemOpen
  \bibfield  {author} {\bibinfo {author} {\bibfnamefont {K.~G.}\ \bibnamefont {Dyall}},\ }\href {\doibase 10.1007/s00214-012-1217-8} {\bibfield  {journal} {\bibinfo  {journal} {Theor. Chem. Acc.}\ }\textbf {\bibinfo {volume} {131}},\ \bibinfo {pages} {1217} (\bibinfo {year} {2012})}\BibitemShut {NoStop}%
\bibitem [{\citenamefont {Skripnikov}\ \emph {et~al.}(2013)\citenamefont {Skripnikov}, \citenamefont {Mosyagin},\ and\ \citenamefont {Titov}}]{Skripnikov:13a}%
  \BibitemOpen
  \bibfield  {author} {\bibinfo {author} {\bibfnamefont {L.~V.}\ \bibnamefont {Skripnikov}}, \bibinfo {author} {\bibfnamefont {N.~S.}\ \bibnamefont {Mosyagin}}, \ and\ \bibinfo {author} {\bibfnamefont {A.~V.}\ \bibnamefont {Titov}},\ }\href {\doibase 10.1016/j.cplett.2012.11.013} {\bibfield  {journal} {\bibinfo  {journal} {Chem. Phys. Lett.}\ }\textbf {\bibinfo {volume} {555}},\ \bibinfo {pages} {79} (\bibinfo {year} {2013})}\BibitemShut {NoStop}%
\bibitem [{\citenamefont {Athanasakis-Kaklamanakis}\ \emph {et~al.}(2025)\citenamefont {Athanasakis-Kaklamanakis}, \citenamefont {Wilkins}, \citenamefont {Skripnikov}, \citenamefont {Koszor{\'u}s}, \citenamefont {Breier}, \citenamefont {Ahmad}, \citenamefont {Au}, \citenamefont {Bai}, \citenamefont {Belo{\v{s}}evi{\'c}}, \citenamefont {Berbalk}, \citenamefont {Berger}, \citenamefont {Bernerd}, \citenamefont {Bissell}, \citenamefont {Borschevsky}, \citenamefont {Brinson}, \citenamefont {Chrysalidis}, \citenamefont {Cocolios}, \citenamefont {de~Groote}, \citenamefont {Dorne}, \citenamefont {Fajardo-Zambrano}, \citenamefont {Field}, \citenamefont {Flanagan}, \citenamefont {Franchoo}, \citenamefont {Garcia~Ruiz}, \citenamefont {Gaul}, \citenamefont {Geldhof}, \citenamefont {Giesen}, \citenamefont {Hanstorp}, \citenamefont {Heinke}, \citenamefont {Imgram}, \citenamefont {Isaev}, \citenamefont {Kyuberis}, \citenamefont {Kujanpää}, \citenamefont {Lalanne}, \citenamefont {Lassègues}, \citenamefont {Lim}, \citenamefont {Liu},
  \citenamefont {Lynch}, \citenamefont {McGlone}, \citenamefont {Mei}, \citenamefont {Neyens}, \citenamefont {Nichols}, \citenamefont {Nies}, \citenamefont {Pašteka}, \citenamefont {Perrett}, \citenamefont {Raggio}, \citenamefont {Reilly}, \citenamefont {Rothe}, \citenamefont {Smets}, \citenamefont {Udrescu}, \citenamefont {van~den Borne}, \citenamefont {Wang}, \citenamefont {Warbinek}, \citenamefont {Wessolek}, \citenamefont {Yang},\ and\ \citenamefont {Zülch}}]{Athanasakis2025}%
  \BibitemOpen
  \bibfield  {author} {\bibinfo {author} {\bibfnamefont {M.}~\bibnamefont {Athanasakis-Kaklamanakis}}, \bibinfo {author} {\bibfnamefont {S.~G.}\ \bibnamefont {Wilkins}}, \bibinfo {author} {\bibfnamefont {L.~V.}\ \bibnamefont {Skripnikov}}, \bibinfo {author} {\bibfnamefont {{\'A}}~\bibnamefont {Koszor{\'u}s}}, \bibinfo {author} {\bibfnamefont {A.~A.}\ \bibnamefont {Breier}}, \bibinfo {author} {\bibfnamefont {O.}~\bibnamefont {Ahmad}}, \bibinfo {author} {\bibfnamefont {M.}~\bibnamefont {Au}}, \bibinfo {author} {\bibfnamefont {S.~W.}\ \bibnamefont {Bai}}, \bibinfo {author} {\bibfnamefont {I.}~\bibnamefont {Belo{\v{s}}evi{\'c}}}, \bibinfo {author} {\bibfnamefont {J.}~\bibnamefont {Berbalk}}, \bibinfo {author} {\bibfnamefont {R.}~\bibnamefont {Berger}}, \bibinfo {author} {\bibfnamefont {C.}~\bibnamefont {Bernerd}}, \bibinfo {author} {\bibfnamefont {M.~L.}\ \bibnamefont {Bissell}}, \bibinfo {author} {\bibfnamefont {A.}~\bibnamefont {Borschevsky}}, \bibinfo {author} {\bibfnamefont {A.}~\bibnamefont {Brinson}}, \bibinfo {author}
  {\bibfnamefont {K.}~\bibnamefont {Chrysalidis}}, \bibinfo {author} {\bibfnamefont {T.~E.}\ \bibnamefont {Cocolios}}, \bibinfo {author} {\bibfnamefont {R.~P.}\ \bibnamefont {de~Groote}}, \bibinfo {author} {\bibfnamefont {A.}~\bibnamefont {Dorne}}, \bibinfo {author} {\bibfnamefont {C.~M.}\ \bibnamefont {Fajardo-Zambrano}}, \bibinfo {author} {\bibfnamefont {R.~W.}\ \bibnamefont {Field}}, \bibinfo {author} {\bibfnamefont {K.~T.}\ \bibnamefont {Flanagan}}, \bibinfo {author} {\bibfnamefont {S.}~\bibnamefont {Franchoo}}, \bibinfo {author} {\bibfnamefont {R.~F.}\ \bibnamefont {Garcia~Ruiz}}, \bibinfo {author} {\bibfnamefont {K.}~\bibnamefont {Gaul}}, \bibinfo {author} {\bibfnamefont {S.}~\bibnamefont {Geldhof}}, \bibinfo {author} {\bibfnamefont {T.~F.}\ \bibnamefont {Giesen}}, \bibinfo {author} {\bibfnamefont {D.}~\bibnamefont {Hanstorp}}, \bibinfo {author} {\bibfnamefont {R.}~\bibnamefont {Heinke}}, \bibinfo {author} {\bibfnamefont {P.}~\bibnamefont {Imgram}}, \bibinfo {author} {\bibfnamefont {T.~A.}\ \bibnamefont
  {Isaev}}, \bibinfo {author} {\bibfnamefont {A.~A.}\ \bibnamefont {Kyuberis}}, \bibinfo {author} {\bibfnamefont {S.}~\bibnamefont {Kujanpää}}, \bibinfo {author} {\bibfnamefont {L.}~\bibnamefont {Lalanne}}, \bibinfo {author} {\bibfnamefont {P.}~\bibnamefont {Lassègues}}, \bibinfo {author} {\bibfnamefont {J.}~\bibnamefont {Lim}}, \bibinfo {author} {\bibfnamefont {Y.~C.}\ \bibnamefont {Liu}}, \bibinfo {author} {\bibfnamefont {K.~M.}\ \bibnamefont {Lynch}}, \bibinfo {author} {\bibfnamefont {A.}~\bibnamefont {McGlone}}, \bibinfo {author} {\bibfnamefont {W.~C.}\ \bibnamefont {Mei}}, \bibinfo {author} {\bibfnamefont {G.}~\bibnamefont {Neyens}}, \bibinfo {author} {\bibfnamefont {M.}~\bibnamefont {Nichols}}, \bibinfo {author} {\bibfnamefont {L.}~\bibnamefont {Nies}}, \bibinfo {author} {\bibfnamefont {L.~F.}\ \bibnamefont {Pašteka}}, \bibinfo {author} {\bibfnamefont {H.~A.}\ \bibnamefont {Perrett}}, \bibinfo {author} {\bibfnamefont {A.}~\bibnamefont {Raggio}}, \bibinfo {author} {\bibfnamefont {J.~R.}\ \bibnamefont
  {Reilly}}, \bibinfo {author} {\bibfnamefont {S.}~\bibnamefont {Rothe}}, \bibinfo {author} {\bibfnamefont {E.}~\bibnamefont {Smets}}, \bibinfo {author} {\bibfnamefont {S.-M.}\ \bibnamefont {Udrescu}}, \bibinfo {author} {\bibfnamefont {B.}~\bibnamefont {van~den Borne}}, \bibinfo {author} {\bibfnamefont {Q.}~\bibnamefont {Wang}}, \bibinfo {author} {\bibfnamefont {J.}~\bibnamefont {Warbinek}}, \bibinfo {author} {\bibfnamefont {J.}~\bibnamefont {Wessolek}}, \bibinfo {author} {\bibfnamefont {X.~F.}\ \bibnamefont {Yang}}, \ and\ \bibinfo {author} {\bibfnamefont {C.}~\bibnamefont {Zülch}},\ }\href {\doibase 10.1038/s41467-025-55977-w} {\bibfield  {journal} {\bibinfo  {journal} {Nat. Comm.}\ }\textbf {\bibinfo {volume} {16}},\ \bibinfo {pages} {2139} (\bibinfo {year} {2025})}\BibitemShut {NoStop}%
\bibitem [{\citenamefont {Bartlett}\ and\ \citenamefont {Musia{\l}}(2007)}]{Bartlett:2007}%
  \BibitemOpen
  \bibfield  {author} {\bibinfo {author} {\bibfnamefont {R.~J.}\ \bibnamefont {Bartlett}}\ and\ \bibinfo {author} {\bibfnamefont {M.}~\bibnamefont {Musia{\l}}},\ }\href {\doibase 10.1103/RevModPhys.79.291} {\bibfield  {journal} {\bibinfo  {journal} {Rev. Mod. Phys.}\ }\textbf {\bibinfo {volume} {79}},\ \bibinfo {pages} {291} (\bibinfo {year} {2007})}\BibitemShut {NoStop}%
\bibitem [{\citenamefont {K\'{a}llay}\ and\ \citenamefont {Gauss}(2005)}]{Kallay:6}%
  \BibitemOpen
  \bibfield  {author} {\bibinfo {author} {\bibfnamefont {M.}~\bibnamefont {K\'{a}llay}}\ and\ \bibinfo {author} {\bibfnamefont {J.}~\bibnamefont {Gauss}},\ }\href {\doibase 10.1063/1.2121589} {\bibfield  {journal} {\bibinfo  {journal} {J. Chem. Phys.}\ }\textbf {\bibinfo {volume} {123}},\ \bibinfo {eid} {214105} (\bibinfo {year} {2005})}\BibitemShut {NoStop}%
\bibitem [{\citenamefont {Dyall}(2002)}]{Dyall:02}%
  \BibitemOpen
  \bibfield  {author} {\bibinfo {author} {\bibfnamefont {K.~G.}\ \bibnamefont {Dyall}},\ }\href {\doibase 10.1007/s00214-002-0388-0} {\bibfield  {journal} {\bibinfo  {journal} {Theor. Chem. Acc.}\ }\textbf {\bibinfo {volume} {108}},\ \bibinfo {pages} {335} (\bibinfo {year} {2002})}\BibitemShut {NoStop}%
\bibitem [{\citenamefont {Saue}\ \emph {et~al.}(2020)\citenamefont {Saue}, \citenamefont {Bast}, \citenamefont {Gomes}, \citenamefont {Jensen}, \citenamefont {Visscher}, \citenamefont {Aucar}, \citenamefont {Di~Remigio}, \citenamefont {Dyall}, \citenamefont {Eliav}, \citenamefont {Fasshauer}, \citenamefont {Fleig}, \citenamefont {Halbert}, \citenamefont {Hedegard}, \citenamefont {Helmich-Paris}, \citenamefont {Ilias}, \citenamefont {Jacob}, \citenamefont {Knecht}, \citenamefont {Laerdahl}, \citenamefont {Vidal}, \citenamefont {Nayak}, \citenamefont {Olejniczak}, \citenamefont {Olsen}, \citenamefont {Pernpointner}, \citenamefont {Senjean}, \citenamefont {Shee}, \citenamefont {Sunaga},\ and\ \citenamefont {van Stralen}}]{Saue:2020}%
  \BibitemOpen
  \bibfield  {author} {\bibinfo {author} {\bibfnamefont {T.}~\bibnamefont {Saue}}, \bibinfo {author} {\bibfnamefont {R.}~\bibnamefont {Bast}}, \bibinfo {author} {\bibfnamefont {A.~S.~P.}\ \bibnamefont {Gomes}}, \bibinfo {author} {\bibfnamefont {H.~J.~A.}\ \bibnamefont {Jensen}}, \bibinfo {author} {\bibfnamefont {L.}~\bibnamefont {Visscher}}, \bibinfo {author} {\bibfnamefont {I.~A.}\ \bibnamefont {Aucar}}, \bibinfo {author} {\bibfnamefont {R.}~\bibnamefont {Di~Remigio}}, \bibinfo {author} {\bibfnamefont {K.~G.}\ \bibnamefont {Dyall}}, \bibinfo {author} {\bibfnamefont {E.}~\bibnamefont {Eliav}}, \bibinfo {author} {\bibfnamefont {E.}~\bibnamefont {Fasshauer}}, \bibinfo {author} {\bibfnamefont {T.}~\bibnamefont {Fleig}}, \bibinfo {author} {\bibfnamefont {L.}~\bibnamefont {Halbert}}, \bibinfo {author} {\bibfnamefont {E.~D.}\ \bibnamefont {Hedegard}}, \bibinfo {author} {\bibfnamefont {B.}~\bibnamefont {Helmich-Paris}}, \bibinfo {author} {\bibfnamefont {M.}~\bibnamefont {Ilias}}, \bibinfo {author} {\bibfnamefont
  {C.~R.}\ \bibnamefont {Jacob}}, \bibinfo {author} {\bibfnamefont {S.}~\bibnamefont {Knecht}}, \bibinfo {author} {\bibfnamefont {J.~K.}\ \bibnamefont {Laerdahl}}, \bibinfo {author} {\bibfnamefont {M.~L.}\ \bibnamefont {Vidal}}, \bibinfo {author} {\bibfnamefont {M.~K.}\ \bibnamefont {Nayak}}, \bibinfo {author} {\bibfnamefont {M.}~\bibnamefont {Olejniczak}}, \bibinfo {author} {\bibfnamefont {J.~M.~H.}\ \bibnamefont {Olsen}}, \bibinfo {author} {\bibfnamefont {M.}~\bibnamefont {Pernpointner}}, \bibinfo {author} {\bibfnamefont {B.}~\bibnamefont {Senjean}}, \bibinfo {author} {\bibfnamefont {A.}~\bibnamefont {Shee}}, \bibinfo {author} {\bibfnamefont {A.}~\bibnamefont {Sunaga}}, \ and\ \bibinfo {author} {\bibfnamefont {J.~N.~P.}\ \bibnamefont {van Stralen}},\ }\href {\doibase 10.1063/5.0004844} {\bibfield  {journal} {\bibinfo  {journal} {J. Chem. Phys.}\ }\textbf {\bibinfo {volume} {152}},\ \bibinfo {pages} {204104} (\bibinfo {year} {2020})}\BibitemShut {NoStop}%
\bibitem [{\citenamefont {K\'{a}llay}\ and\ \citenamefont {Surj\'{a}n}(2001)}]{Kallay:1}%
  \BibitemOpen
  \bibfield  {author} {\bibinfo {author} {\bibfnamefont {M.}~\bibnamefont {K\'{a}llay}}\ and\ \bibinfo {author} {\bibfnamefont {P.~R.}\ \bibnamefont {Surj\'{a}n}},\ }\href {\doibase 10.1063/1.1383290} {\bibfield  {journal} {\bibinfo  {journal} {J. Chem. Phys.}\ }\textbf {\bibinfo {volume} {115}},\ \bibinfo {pages} {2945} (\bibinfo {year} {2001})}\BibitemShut {NoStop}%
\bibitem [{\citenamefont {K\'{a}llay}\ \emph {et~al.}(2002)\citenamefont {K\'{a}llay}, \citenamefont {Szalay},\ and\ \citenamefont {Surj\'{a}n}}]{Kallay:2}%
  \BibitemOpen
  \bibfield  {author} {\bibinfo {author} {\bibfnamefont {M.}~\bibnamefont {K\'{a}llay}}, \bibinfo {author} {\bibfnamefont {P.~G.}\ \bibnamefont {Szalay}}, \ and\ \bibinfo {author} {\bibfnamefont {P.~R.}\ \bibnamefont {Surj\'{a}n}},\ }\href {\doibase 10.1063/1.1483856} {\bibfield  {journal} {\bibinfo  {journal} {J. Chem. Phys.}\ }\textbf {\bibinfo {volume} {117}},\ \bibinfo {pages} {980} (\bibinfo {year} {2002})}\BibitemShut {NoStop}%
\bibitem [{\citenamefont {Oleynichenko}\ \emph {et~al.}(2020)\citenamefont {Oleynichenko}, \citenamefont {Zaitsevskii},\ and\ \citenamefont {Eliav}}]{Oleynichenko_EXPT}%
  \BibitemOpen
  \bibfield  {author} {\bibinfo {author} {\bibfnamefont {A.~V.}\ \bibnamefont {Oleynichenko}}, \bibinfo {author} {\bibfnamefont {A.}~\bibnamefont {Zaitsevskii}}, \ and\ \bibinfo {author} {\bibfnamefont {E.}~\bibnamefont {Eliav}},\ }in\ \href {\doibase 10.1007/978-3-030-64616-5_33} {\emph {\bibinfo {booktitle} {Supercomputing}}},\ Vol.\ \bibinfo {volume} {1331},\ \bibinfo {editor} {edited by\ \bibinfo {editor} {\bibfnamefont {V.}~\bibnamefont {Voevodin}}\ and\ \bibinfo {editor} {\bibfnamefont {S.}~\bibnamefont {Sobolev}}}\ (\bibinfo  {publisher} {Springer International Publishing},\ \bibinfo {address} {Cham},\ \bibinfo {year} {2020})\ pp.\ \bibinfo {pages} {375--386}\BibitemShut {NoStop}%
\bibitem [{\citenamefont {Oleynichenko}\ \emph {et~al.}(2021)\citenamefont {Oleynichenko}, \citenamefont {Zaitsevskii},\ and\ \citenamefont {Eliav}}]{EXPT_website}%
  \BibitemOpen
  \bibfield  {author} {\bibinfo {author} {\bibfnamefont {A.}~\bibnamefont {Oleynichenko}}, \bibinfo {author} {\bibfnamefont {A.}~\bibnamefont {Zaitsevskii}}, \ and\ \bibinfo {author} {\bibfnamefont {E.}~\bibnamefont {Eliav}},\ }\href@noop {} {} (\bibinfo {year} {2021}),\ \bibinfo {note} {{EXP-T}, an extensible code for {F}ock space relativistic coupled cluster calculations (see \url{http://www.qchem.pnpi.spb.ru/expt})}\BibitemShut {NoStop}%
\bibitem [{\citenamefont {Tupitsyn}\ \emph {et~al.}(2002)\citenamefont {Tupitsyn}, \citenamefont {Deyneka},\ and\ \citenamefont {Bratzev}}]{HFD}%
  \BibitemOpen
  \bibfield  {author} {\bibinfo {author} {\bibfnamefont {I.~I.}\ \bibnamefont {Tupitsyn}}, \bibinfo {author} {\bibfnamefont {G.~B.}\ \bibnamefont {Deyneka}}, \ and\ \bibinfo {author} {\bibfnamefont {V.~F.}\ \bibnamefont {Bratzev}},\ }\href@noop {} {\enquote {\bibinfo {title} {{{\sc hfd}}},}\ } (\bibinfo {year} {1977--2002}),\ \bibinfo {note} {{\sc hfd}, a program for atomic finite-difference four-component {D}irac-{H}artree-{F}ock calculations on the base of the HFD code~\cite{Bratzev:77}}\BibitemShut {NoStop}%
\bibitem [{\citenamefont {Tupitsyn}(2003)}]{HFDB}%
  \BibitemOpen
  \bibfield  {author} {\bibinfo {author} {\bibfnamefont {I.~I.}\ \bibnamefont {Tupitsyn}},\ }\href@noop {} {\enquote {\bibinfo {title} {{{\sc hfdb}}},}\ } (\bibinfo {year} {2003}),\ \bibinfo {note} {{\sc hfdb}, a program for atomic finite-difference four-component {D}irac-{H}artree-{F}ock-{B}reit calculations written on the base of the {\sc hfd} code~\cite{Bratzev:77}}\BibitemShut {NoStop}%
\bibitem [{\citenamefont {Wood}\ and\ \citenamefont {Andrew}(1968)}]{Wood:68}%
  \BibitemOpen
  \bibfield  {author} {\bibinfo {author} {\bibfnamefont {D.~R.}\ \bibnamefont {Wood}}\ and\ \bibinfo {author} {\bibfnamefont {K.~L.}\ \bibnamefont {Andrew}},\ }\href {\doibase 10.1364/JOSA.58.000818} {\bibfield  {journal} {\bibinfo  {journal} {J. Opt. Soc. Am.}\ }\textbf {\bibinfo {volume} {58}},\ \bibinfo {pages} {818} (\bibinfo {year} {1968})}\BibitemShut {NoStop}%
\bibitem [{\citenamefont {King}(1963)}]{King:63}%
  \BibitemOpen
  \bibfield  {author} {\bibinfo {author} {\bibfnamefont {W.~H.}\ \bibnamefont {King}},\ }\href {\doibase 10.1364/JOSA.53.000638} {\bibfield  {journal} {\bibinfo  {journal} {J. Opt. Soc. Am.}\ }\textbf {\bibinfo {volume} {53}},\ \bibinfo {pages} {638} (\bibinfo {year} {1963})}\BibitemShut {NoStop}%
\bibitem [{\citenamefont {York}\ \emph {et~al.}(2004)\citenamefont {York}, \citenamefont {Evensen}, \citenamefont {Mart{\'\i}nez},\ and\ \citenamefont {De~Basabe~Delgado}}]{York04}%
  \BibitemOpen
  \bibfield  {author} {\bibinfo {author} {\bibfnamefont {D.}~\bibnamefont {York}}, \bibinfo {author} {\bibfnamefont {N.~M.}\ \bibnamefont {Evensen}}, \bibinfo {author} {\bibfnamefont {M.~L.}\ \bibnamefont {Mart{\'\i}nez}}, \ and\ \bibinfo {author} {\bibfnamefont {J.}~\bibnamefont {De~Basabe~Delgado}},\ }\href {\doibase 10.1119/1.1632486} {\bibfield  {journal} {\bibinfo  {journal} {Am. J. Phys.}\ }\textbf {\bibinfo {volume} {72}},\ \bibinfo {pages} {367} (\bibinfo {year} {2004})}\BibitemShut {NoStop}%
\bibitem [{\citenamefont {Bratzev}\ \emph {et~al.}(1977)\citenamefont {Bratzev}, \citenamefont {Deyneka},\ and\ \citenamefont {Tupitsyn}}]{Bratzev:77}%
  \BibitemOpen
  \bibfield  {author} {\bibinfo {author} {\bibfnamefont {V.~F.}\ \bibnamefont {Bratzev}}, \bibinfo {author} {\bibfnamefont {G.~B.}\ \bibnamefont {Deyneka}}, \ and\ \bibinfo {author} {\bibfnamefont {I.~I.}\ \bibnamefont {Tupitsyn}},\ }\href@noop {} {\bibfield  {journal} {\bibinfo  {journal} {Bull.\ Acad.\ Sci.\ USSR, Phys.\ Ser.}\ }\textbf {\bibinfo {volume} {41}},\ \bibinfo {pages} {173} (\bibinfo {year} {1977})}\BibitemShut {NoStop}%
\end{thebibliography}
\end{document}